\documentclass[aps,prb,twocolumn,superscriptaddress,floatfix,amsmath,amssymb]{revtex4-2}
\usepackage[utf8]{inputenc}
\usepackage[T1]{fontenc}
\usepackage{graphicx}
\usepackage{physics}
\usepackage{xcolor}
\usepackage[colorlinks=true,linkcolor=blue,citecolor=blue,urlcolor=blue]{hyperref}
\graphicspath{{figures/}}

\begin{document}

\title{Electron spin-bath limited coherence of the V$_{\text{B}}^-$ center in hexagonal boron nitride}

\author{D\'{a}niel Tibor Pozs\'{a}r}
\affiliation{Department of Physics of Complex Systems, E\"{o}tv\"{o}s Lor\'{a}nd University, Egyetem t\'{e}r 1-3, H-1053 Budapest, Hungary}
\affiliation{MTA-ELTE Lend\"{u}let ``Momentum'' NewQubit Research Group, P\'{a}zm\'{a}ny P\'{e}ter S\'{e}t\'{a}ny 1/A, 1117 Budapest, Hungary}
\author{Adalbert Tibi\'{a}ssy}
\affiliation{Department of Physics of Complex Systems, E\"{o}tv\"{o}s Lor\'{a}nd University, Egyetem t\'{e}r 1-3, H-1053 Budapest, Hungary}
\affiliation{MTA-ELTE Lend\"{u}let ``Momentum'' NewQubit Research Group, P\'{a}zm\'{a}ny P\'{e}ter S\'{e}t\'{a}ny 1/A, 1117 Budapest, Hungary}
\author{Andr\'{a}s T\'{a}rk\'{a}nyi}
\affiliation{Department of Physics of Complex Systems, E\"{o}tv\"{o}s Lor\'{a}nd University, Egyetem t\'{e}r 1-3, H-1053 Budapest, Hungary}
\affiliation{MTA-ELTE Lend\"{u}let ``Momentum'' NewQubit Research Group, P\'{a}zm\'{a}ny P\'{e}ter S\'{e}t\'{a}ny 1/A, 1117 Budapest, Hungary}
\author{Roland Weiszm\"{u}ller}
\affiliation{Department of Physics of Complex Systems, E\"{o}tv\"{o}s Lor\'{a}nd University, Egyetem t\'{e}r 1-3, H-1053 Budapest, Hungary}
\affiliation{MTA-ELTE Lend\"{u}let ``Momentum'' NewQubit Research Group, P\'{a}zm\'{a}ny P\'{e}ter S\'{e}t\'{a}ny 1/A, 1117 Budapest, Hungary}
\author{Zolt\'{a}n Tajkov}
\affiliation{Department of Physics of Complex Systems, E\"{o}tv\"{o}s Lor\'{a}nd University, Egyetem t\'{e}r 1-3, H-1053 Budapest, Hungary}
\affiliation{Centre for Energy Research, Institute of Technical Physics and Materials Science, 1121 Budapest, Hungary}
\author{Vincent Jacques}
\affiliation{Laboratoire Charles Coulomb, Universit\'{e} de Montpellier and CNRS, Montpellier, France}
\author{L\'{a}szl\'{o} Oroszl\'{a}ny}
\affiliation{Department of Physics of Complex Systems, E\"{o}tv\"{o}s Lor\'{a}nd University, Egyetem t\'{e}r 1-3, H-1053 Budapest, Hungary}
\author{Viktor Iv\'{a}dy}
\email{ivady.viktor@ttk.elte.hu}
\affiliation{Department of Physics of Complex Systems, E\"{o}tv\"{o}s Lor\'{a}nd University, Egyetem t\'{e}r 1-3, H-1053 Budapest, Hungary}
\affiliation{MTA-ELTE Lend\"{u}let ``Momentum'' NewQubit Research Group, P\'{a}zm\'{a}ny P\'{e}ter S\'{e}t\'{a}ny 1/A, 1117 Budapest, Hungary}

\date{\today}

\begin{abstract}
The negatively charged boron vacancy ($V_{\text{B}}^-$) in hexagonal boron nitride (hBN) has emerged as a promising and highly integrable platform for nanoscale quantum sensing. However, a comprehensive microscopic understanding of the mechanisms limiting its spin coherence remains elusive. Here, we present a systematic investigation of the decoherence dynamics of the $V_{\text{B}}^-$ center in a range of spin environments, including spin-1/2 electron spin baths, spin-1 defect baths, and baths formed by other $V_{\text{B}}^-$ centers. Using cluster-correlation expansion simulations, we examine the effects of the magnetic field, the defect concentration, the $V_{\text{B}}^-$ spin polarization, dynamical decoupling, and the host-material thickness. We find that the coherence time follows simple universal scaling laws with the defect concentration, the number of decoupling pulses, and the sample thickness, which originate from the scale invariance of dilute dipolar spin baths. Our results demonstrate that a dense $V_{\text{B}}^-$ ensemble is particularly harmful, since the microwave pulses act on a sizable fraction of the $V_{\text{B}}^-$ centers, giving rise to instantaneous diffusion that cannot be removed by dynamical decoupling or optical polarization. Exfoliating the host below a density-dependent crossover thickness of about 10 to 20~nm considerably reduces the paramagnetic noise, but suppresses the spin-1/2 bath much more strongly than the instantaneous diffusion, which therefore dominates in few-layer flakes hosting dense $V_{\text{B}}^-$ ensembles. The stretch exponents of the coherence decay reveal the crossover from three- to two-dimensional spin baths and distinguish fluctuating spin baths from quasi-static interactions. We condense these results into simple formulas for estimating the coherence time of realistic samples and use them to interpret the broad spread of reported coherence times. Our analysis thus provides design principles for optimizing $V_{\text{B}}^-$center-based quantum sensors and spintronic devices, while the identified scaling laws apply to other solid-state spin qubits in dilute electron spin baths as well.
\end{abstract}

\maketitle

\section{Introduction}

Over the past two decades, the nitrogen-vacancy (NV) center in diamond~\cite{DohertyNVreview} has become the most prominent platform for nanoscale quantum sensing~\cite{taylor_high-sensitivity_2008,rondin_magnetometry_2014,DegenRMP2017}. Its robust room-temperature optical spin initialization and readout~\cite{Gruber:Science1997,Jelezko:PRL200492}, together with long spin coherence times~\cite{Balasubramanian:NatMat2009,bar-gill_solid-state_2013}, have enabled a broad range of applications across condensed-matter physics, chemistry, biology, and materials science~\cite{Schirhagl2014,DegenRMP2017}. NV center-based magnetometers~\cite{rondin_magnetometry_2014,DegenRMP2017} have been employed for imaging of nanoscale magnetic textures~\cite{Tetienne2014,Thiel2016}, current distributions \cite{tetienne_quantum_2017}, and protein scale NMR \cite{lovchinsky_nuclear_2016}, while continuous advances in sample engineering have led to specialized sensing platforms based on nanodiamonds, nanopillars, and isotopically purified diamond layers~\cite{march_long_2023,rovny_nanoscale_2024}. More recently, correlation-based sensing protocols and multi-defect measurement schemes have been developed to extend the sensitivity and functionality of quantum sensors beyond the limits of single-spin measurements~\cite{rovny_nanoscale_2022,shen_detection_2023,cambria_scalable_2025,lu_dynamical_2026}.

Despite these successes, there are still several fundamental challenges. The high refractive index of diamond limits photon extraction efficiency and often necessitates sophisticated nanophotonic structures to achieve efficient optical readout. Furthermore, the three-dimensional nature of diamond hinders proximity sensing applications, where minimizing the distance between the sensor and the target system is critical. Surface-induced charge and magnetic noise can degrade both the optical and spin properties of near-surface NV centers~\cite{myers_probing_2014,romach_spectroscopy_2015,kim_decoherence_2015} and limit their performance in practical sensing applications. The optimal depth for maximizing the sensitivity was found to be as large as $\approx$30~nm~\cite{zhao_sub-nanotesla_2023}, clearly limiting the spatial resolution. These considerations motivated the search for alternative host materials that naturally provide reduced dimensionality and improved accessibility of the sensing spin to the external environment.

The discovery of optically addressable spin defects in van der Waals materials has opened a promising new avenue for quantum sensing. Owing to their layered structure, individual spin defects can be positioned within only a few atomic layers of the sample surface, offering unique opportunities for ultra-near-field sensing. Among these systems, the negatively charged boron vacancy ($V_{\mathrm{B}}^{-}$) center~\cite{gottscholl_initialization_2020,ivady_ab_2020} in hexagonal boron nitride (hBN) has become one of the most intensively studied defect platforms. The $V_{\mathrm{B}}^{-}$ center exhibits a spin-triplet ground state~\cite{gottscholl_initialization_2020,ivady_ab_2020} that can be initialized and detected through optically detected magnetic resonance (ODMR) under ambient conditions~\cite{gottscholl_initialization_2020,gottscholl_spin_2021}, even in atomically thin flakes~\cite{Durand-2023,clua-provost_impact_2024,jules_non-radiative_2025,fraunie_charge_2025}. Furthermore, the center can be used as a temperature, pressure, and magnetic field sensor~\cite{gottscholl_spin_2021,whitefield_magnetic_2023,zhong_ultrasensitive_2025} and to implement sensing foils to directly image magnetic structures~\cite{kumar_magnetic_2022,healey_quantum_2022,huang_wide_2022,he_probing_2025} and spin wave excitations~\cite{zhou_sensing_2024}. These properties make hBN an attractive candidate for integrated and low-dimensional quantum sensing~\cite{daly_prospects_2025,biswas_quantum_2025}.

A central challenge for the development of hBN-based quantum devices is understanding and ultimately overcoming the mechanisms that limit coherence time. Unlike diamond, hBN hosts a dense bath of naturally abundant nuclear spins, including spin-3 $^{10}$B, spin-3/2 $^{11}$B, spin-1 $^{14}$N, and spin-1/2 $^{15}$N isotopes. Consequently, nuclear-spin-induced magnetic noise has long been expected to be the dominant decoherence source. Recent theoretical studies have established a microscopic picture of nuclear-spin-driven decoherence and predicted coherence times ranging from the sub-microsecond regime at low magnetic fields to tens of microseconds at elevated fields~\cite{tarkanyi_understanding_2026,lee_magnetic-field_2026}. Furthermore, recent studies showed that at low magnetic fields the dominant nuclear noise originates from the boron nuclei in the layers adjacent to the $V_{\text{B}}^-$ center that can be removed in a monolayer~\cite{tarkanyi_understanding_2026,florez_tuning_2026}. Geometry effects are especially important for hBN centers, where the host material can be exfoliated from bulk crystals down to only a few atomic layers, fundamentally altering both the dimensionality and dynamics of the spin bath.

Experimental studies on isotopically engineered materials further confirmed the importance of the nuclear spin environment~\cite{haykal_decoherence_2022,gong_isotope_2024}. Nevertheless, the substantial spread of experimentally measured coherence times, ranging from 46~ns to 15~$\mu$s~\cite{gottscholl_spin_2021,liu_coherent_2022,haykal_decoherence_2022,murzakhanov_electronnuclear_2022,rizzato_extending_2023,ramsay_coherence_2023,gong_coherent_2023,gong_isotope_2024}, cannot be fully explained by nuclear-spin noise alone, suggesting that additional magnetic noise sources may also contribute significantly to decoherence~\cite{haykal_decoherence_2022,gong_coherent_2023}. Indeed, there are experimental evidences of spin-1/2 paramagnetic impurities and intrinsic defects~\cite{haykal_decoherence_2022,baber_excited_2022,scholten_multi-species_2024} and of surrounding $V_{\mathrm{B}}^{-}$ centers coupled to the probed $V_{\mathrm{B}}^{-}$ center~\cite{gong_coherent_2023}.
Although these defects are expected to generate strong dipolar magnetic noise, a systematic understanding of their effect on the coherence properties of the $V_{\mathrm{B}}^{-}$ center is still lacking. In particular, the dependence of coherence on defect concentration, bath composition, bath polarization, dynamical decoupling, and sample thickness has not been established.

\begin{figure}[t]
    \centering
    \includegraphics[width=\columnwidth]{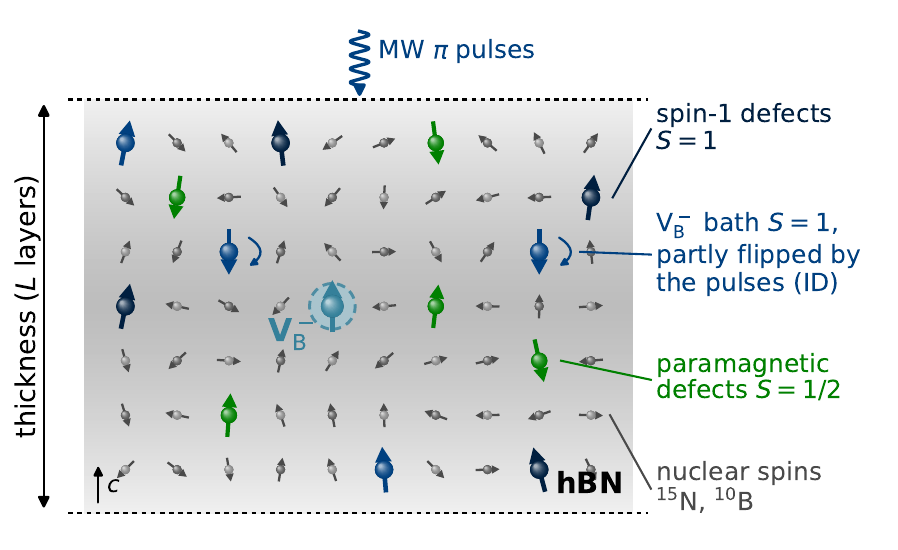}
    \caption{ Schematic illustration of the magnetic noise sources of the $V_{\text{B}}^-$ center considered in this work. The probed $V_{\text{B}}^-$ center (highlighted by the dashed circle) is located in an hBN flake of $L$ layers and is surrounded by nuclear spins ($^{15}$N and $^{10}$B, grey), spin-1/2 paramagnetic defects (green), spin-1 defects other than the $V_{\text{B}}^-$ center (dark blue), and other $V_{\text{B}}^-$ centers (blue). The microwave $\pi$ pulses that drive the probed center also flip a fraction $f$ of the bath $V_{\text{B}}^-$ centers (curved arrows), which gives rise to instantaneous diffusion.}
    \label{fig:fig0}
\end{figure}

Here, we present a comprehensive theoretical investigation of the coherence properties of the $V_{\mathrm{B}}^{-}$ center in realistic hBN spin environments. Using generalized cluster-correlation expansion simulations, we systematically examine decoherence arising from spin-$1/2$ and spin-1 electron spin baths and baths formed by other $V_{\mathrm{B}}^{-}$ centers, see Fig.~\ref{fig:fig0}. We analyze the influence of magnetic field, spin-bath concentration, $V_{\mathrm{B}}^{-}$ spin polarization, the number of refocusing pulses in dynamic decoupling, and host-material thickness on the coherence dynamics. We show that the coherence time follows a universal inverse scaling law with spin-bath concentration over two orders of magnitude, largely independent of the microscopic nature of the electronic spin bath. We also demonstrate that the coherence decays exponentially, which implies that the dephasing rates of independent noise sources can simply be summed up. We also show that the $V_{\mathrm{B}}^{-}$ ensemble itself plays a special role, since it is driven together with the probed center and thus causes instantaneous diffusion that is not suppressed by dynamical decoupling. Furthermore, we identify cross-relaxation resonances between the probed center and the bath spins, which appear at characteristic magnetic fields and can be used to identify the type of the spin bath. Finally, we demonstrate that engineering the thickness of hBN flakes provides an effective route for extending coherence by modifying both the amplitude and the dimensionality of the magnetic noise environment, in agreement with recent experiments on few-layer hBN~\cite{clua-provost_spin_2026,lee_infinite-temperature_2026}. We show that the stretch exponents of the coherence decay follow the predictions for $D$-dimensional dipolar spin baths~\cite{davis_probing_2023}, which distinguishes fluctuating spin baths from the quasi-static interactions causing instantaneous diffusion. We summarize our results in a set of simple formulas, which we use to interpret recent experiments. Our results thus establish a unified microscopic framework for understanding decoherence in hBN and provide practical guidelines for the design and optimization of hBN-based quantum sensing platforms. Since the derived scaling laws rely only on the dipolar nature of the couplings, they are applicable to other spin qubits.

\section{Results}

\subsection{Intrinsic magnetic noise sources}
In a semiconductor host composed of light elements, the magnetic noise originating from the evolution of the spin bath surrounding the point-defect qubits is the major source of decoherence. To fully understand this, complex spin bath configurations must be taken into consideration. The spin species considered in this work are summarized in Fig.~\ref{fig:fig0}. Wide-bandgap semiconductors, such as hBN, can host multiple spin species, including nuclear spins and paramagnetic point defects. While nuclear spins are well-known unavoidable intrinsic magnetic noise sources in hBN, the microscopic origins of electronic spin noise sources can vary from sample to sample. Considering spin-$1/2$ defects, the most probable sources are the neutral carbon substitutional defects, C$_{\text{B}}$ and C$_{\text{N}}$, which can be found in large concentrations in as-grown hBN samples~\cite{marek_thermodynamics_2022}. In irradiated samples, additional spin-$1/2$ magnetic noise sources may be created, such as neutral vacancies and vacancy-impurity complexes with carbon and oxygen~\cite{weston_native_2018}. Concerning spin-1 paramagnetic defects, the most probable magnetic noise source is the $V_{\text{B}}^-$ spin bath itself. Indeed, thermal neutron irradiation can lead to very high concentrations, up $10^{20}$~cm$^{-3}$, of $V_{\text{B}}^-$ centers through $^{10}\text{B} \rightarrow {}^{7}\text{Li}$ transmutation causing minimal further damage to the hBN lattice~\cite{li_defect_2021}. For reference, the density of boron sites in hBN is $5.5 \times 10^{22}$~cm$^{-3}$, thus $10^{19}$~cm$^{-3}$ and $10^{20}$~cm$^{-3}$ correspond to 180~ppm and 0.18\% of the boron sites, respectively. Other possible spin-$1$ defects include the symmetric carbon tetramer~\cite{marek_thermodynamics_2022,benedek_symmetric_2023}, which is expected in carbon-doped samples~\cite{marek_thermodynamics_2022}, and the boron divacancy center~\cite{babar_low-symmetry_2024}, which is expected in highly irradiated samples. Furthermore, recent experiments have reported carbon- and potentially oxygen-related defects exhibiting mixed spin-$1/2$ and spin-1 magnetic resonance signatures~\cite{chejanovsky_single-spin_2021,stern_quantum_2024,gao_single_2025,robertson_charge_2025,whitefield_narrowband_2026}. Since the existence and/or the microscopic origin of the aforementioned defects has not been experimentally verified, in our study we consider a generic spin-1 defect bath whose zero-field splitting differs from that of the $V_{\text{B}}^-$ center. In particular, we consider $D_{\textrm{bath}} = 2.0$~GHz with a preferential quantization axis perpendicular to the plane.

Importantly, due to the ODMR activity of the $V_{\text{B}}^-$ centers, the $V_{\text{B}}^-$ bath is expected to be partially polarized into the $m_S=0$ state under optical pumping, in contrast to, for example, the nuclear and spin-$1/2$ electron baths~\cite{gottscholl_initialization_2020,clua-provost_spin-dependent_2024}. Furthermore, since the microwave (MW) pulses act on all the $V_{\text{B}}^-$ centers \emph{simultaneously resonant with the drive}, the refocusing pulses flip a fraction $f$ of the bath $V_{\text{B}}^-$ spins together with the probed center, see Fig.~\ref{fig:fig0}. This fraction is determined by the excitation bandwidth of the pulses relative to the hyperfine-split and inhomogeneously broadened ODMR line of the ensemble. Consequently, the part of the dipolar interaction between the $V_{\text{B}}^-$ centers that is invariant under this joint rotation is not refocused, and the phase uncertainty accumulates rather than cancels out in Hahn-echo, CPMG, and XY8 dynamical decoupling sequences~\cite{gong_coherent_2023}. This effect is known as instantaneous diffusion in pulsed electron paramagnetic resonance~\cite{klauder_spectral_1962,salikhov_theory_1981,schweiger_principles_2001,tyryshkin_electron_2012}. Therefore, decoherence in a dense, self-interacting $V_{\text{B}}^-$ center bath requires special considerations.

As a first step, we discuss that the four different species of paramagnetic noise sources decouple from each other in non-zero magnetic fields. To this end, we define the Hamiltonian of the spin system and investigate the possible dynamical processes that lead to magnetic noise affecting the phase of a central $V_{\text{B}}^-$ center. In simple terms, the Hamiltonian can be expressed as
\begin{equation} \label{eq:fullH}
    H = H_{\text{V}_{\text{B}}} + H_{\text{int}} + H_{\text{bath}},
\end{equation}
where $H_{\text{V}_{\text{B}}}$ is the Hamiltonian of the probed $V_{\text{B}}^-$ center, including the Zeeman and zero-field splitting (ZFS) interaction terms. The axial ZFS parameter is $D = 3.48$~GHz at room temperature~\cite{gottscholl_initialization_2020}, and the transverse parameter varies between $E = 50\text{ to }100$~MHz and originates from environmental charge noise~\cite{Udvarhelyi-2023}. For simplicity, we neglect the transverse ZFS interaction, as it is effective only near $B=0$.

The second term on the r.h.s.\ of Eq.~(\ref{eq:fullH}) represents the interaction between the $V_{\text{B}}^-$ center and the surrounding spin bath, which can be written as
\begin{equation}
    H_{\text{int}} = \sum_i \hat{S} \mathbf{A}^{(i)} \hat{I}^{(i)} + \sum_j \hat{S} \mathbf{J}^{(j)} \hat{\mathcal{S}}^{(j)},
\end{equation}
including the hyperfine interaction terms with nuclear spins $\hat{I}^{(i)}$ and magnetic dipole-dipole interaction terms with paramagnetic defect spins $\hat{\mathcal{S}}^{(j)}$. The corresponding tensorial coupling terms are the hyperfine tensors $\mathbf{A}^{(i)}$ and the dipolar coupling tensors $\mathbf{J}^{(j)}$, respectively. Among other effects, $H_{\text{int}}$ term is responsible for mediating the dynamics of the bath to the central $V_{\text{B}}^-$ center in the form of an effective magnetic field fluctuation. Furthermore, under specific circumstances, this term itself induces dynamics in the spin bath through the interaction term $ \hat{S}_z ( J^{(i)}_{zx} \hat{\mathcal{S}}_{x}^{(i)} + J^{(i)}_{zy} \hat{\mathcal{S}}_y^{(i)})$. Here, the central spin $\hat{S}$ of the probed $V_{\text{B}}^-$ center induces the precession of the bath spins $\hat{\mathcal{S}}^{(i)}$ around an axis tilted from the quantization axis $z$. While this process is crucial for the nuclear spin bath at low magnetic fields~\cite{tarkanyi_understanding_2026}, it can be safely neglected for the spin-$1/2$ bath at most magnetic field values. Indeed, for a spin-$1/2$ bath, the Zeeman splitting of the bath spins suppresses this process when $J^{(i)}_{z\{x,y\}} \ll g_e \mu_{\text{B}} B$. Even for a strongly coupled spin bath of $\max_i \left | J^{(i)}_{z\{x,y\}} \right | \approx 1$~MHz, an external magnetic field as small as $B=0.35$~mT is sufficient to suppress the $V_{\text{B}}^-$ center-induced precession of the electron spins. For a spin-$1$ bath of defects (other than the $V_{\text{B}}^-$ center), the zero-field splitting of the bath spins suppresses this effect even at zero magnetic field. Therefore, for an electron spin bath, the interaction term $H_{\text{int}}$ is dominantly responsible for transforming the bath noise to phase uncertainty through the secular interaction term and not for the magnetic noise itself.

Magnetic noise beyond tilted-axis precession can originate from the bath Hamiltonian $H_{\text{bath}}$, which includes the following 4+7 terms in the most general case
\begin{equation}
\begin{split}
H_{\text{bath}} ={}& H_{\text{nuc}} + H_{\text{spin-}1/2} + H_{\text{spin-}1} + H_{\text{VB-bath}} \\
&+ H_{\text{nuc}}^{\text{nuc}} + H_{\text{spin-}1/2}^{\text{spin-}1/2} + H_{\text{spin-}1/2}^{\text{spin-}1} + H_{\text{spin-}1}^{\text{spin-}1} \\
&+ H_{\text{nuc}}^{\text{spin-}1/2} + H_{\text{nuc}}^{\text{spin-}1} + H_{\text{VB-bath}}^{\text{VB-bath}},
\end{split}
\end{equation}
where the single spin type Hamiltonians terms $H_{\text{type 1}}$ include the Zeeman interaction terms of the considered bath spins, and for the $S > 1/2$ electron spin bath, it also includes the ZFS term, while for $I > 1/2$ nuclear spin bath, it also includes the quadrupole splitting (QS) interaction terms as
\begin{equation}
    H_{\text{type 1}} = H^{\text{type 1}}_{\text{Zeeman}} + H^{\text{type 1}}_{\text{ZFS/QS}} \left[ S \text{ or } I > 1/2 \right]\text{,}
\end{equation}
while the $H_{\text{type 2}}^{\text{type 1}}$ terms represent either the hyperfine or the magnetic dipole-dipole interaction Hamiltonian between a bath of spin type 1 and spin type 2.

For interactions between distinct spin species, either the diagonal Zeeman or the ZFS interaction terms give rise to an energy splitting that suppresses the generally much weaker off-diagonal components of the dipole-dipole interaction term. This means that a secular approximation can be used for the $H_{\text{type 2}}^{\text{type 1}}$ interaction Hamiltonian term, giving rise to a diagonal Hamiltonian with no spin-flipping terms. Consequently, from the heterospin interactions, we cannot expect magnetic noise as these distinct spin species effectively decouple due to either a non-zero ZFS term or the Zeeman term for $B>0.35$~mT.
 Exceptions to this are specific magnetic field regions where bath and probe transition energies coincide.

\begin{figure*}[t]
    \centering
    \includegraphics[width=\textwidth]{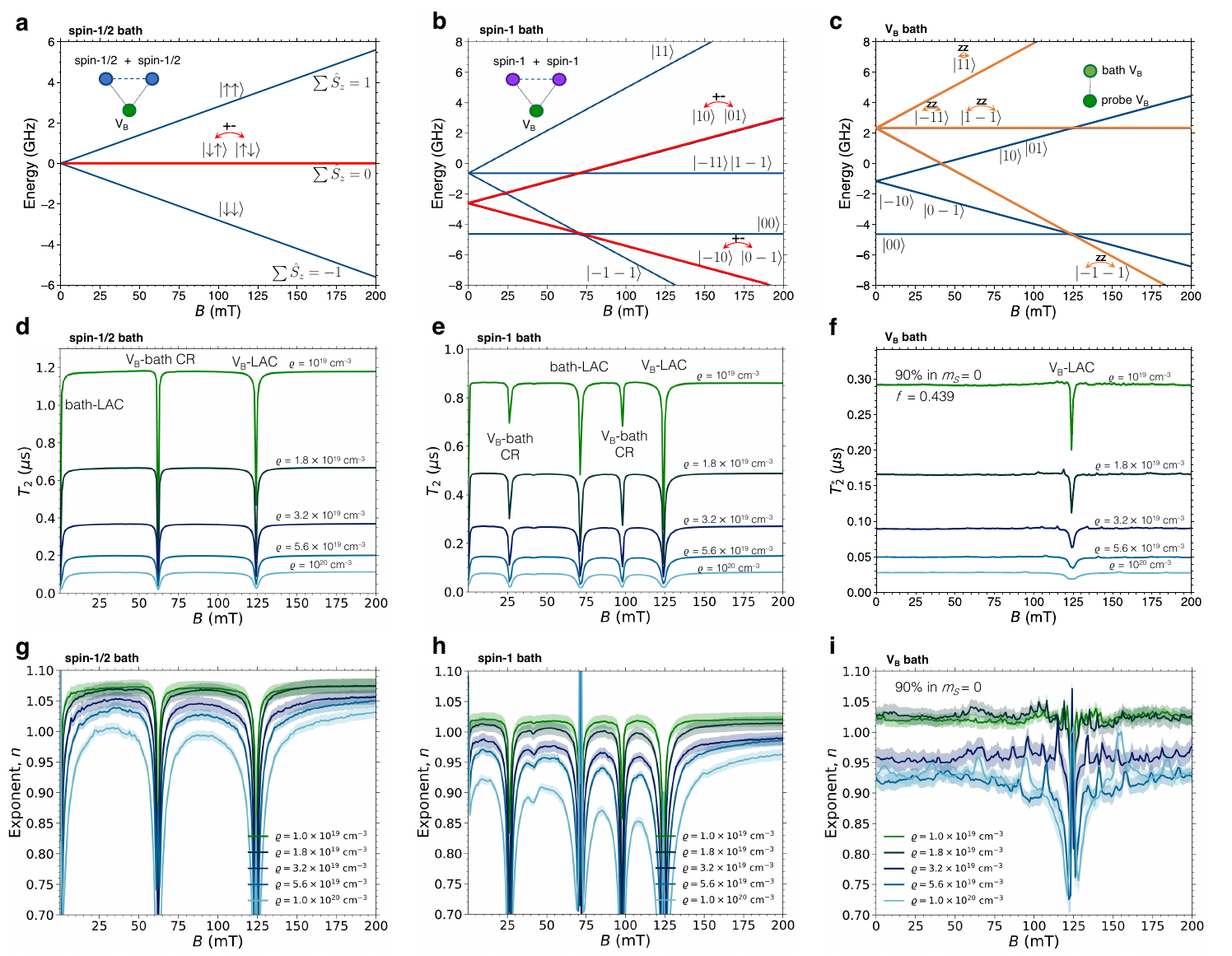}
    \caption{ Magnetic field dependence of the coherence time of the $V_{\text{B}}^-$ center in three different electron spin baths. \textbf{a} Energy levels of a system of two spin-$1/2$ bath spins as a function of the magnetic field. Red color highlights the degenerate $\left|\uparrow\downarrow\right\rangle$ and $\left|\downarrow\uparrow\right\rangle$ levels of the $\sum \hat{S}_z = 0$ subspace, where spin flip-flop processes are enabled by the dipole-dipole coupling, thereby giving rise to magnetic noise. The inset illustrates the central $V_{\text{B}}^-$ center coupled to two bath spins. \textbf{b} Energy levels of two spin-1 bath spins with a zero-field splitting of $D_{\text{bath}} = 2$~GHz. Red color highlights the degenerate $\left|1, 0\right\rangle$, $\left|0, 1\right\rangle$ and $\left|-1, 0\right\rangle$, $\left|0, -1\right\rangle$ pairs of states, where flip-flop processes can occur at any magnetic field. Additional degeneracies appear at the ground-state level anticrossing (GSLAC) of the bath spins at $B = D_{\text{bath}}/(g\mu_{\text{B}}) \approx 71$~mT. \textbf{c} Energy levels of two $V_{\text{B}}^-$ centers, a probe and a bath $V_{\text{B}}^-$ center ($D = 3.48$~GHz), with the GSLAC at $\approx 124$~mT. Orange color highlights the states in which both centers have non-zero $m_S$ and thus interact through the secular $\hat{S}_z\hat{\mathcal{S}}_z$ term of the dipolar interaction responsible for the instantaneous diffusion. \textbf{d-f} Magnetic field dependence of the Hahn-echo coherence time for five bath densities in a spin-$1/2$ bath (\textbf{d}), a spin-1 bath (\textbf{e}), and a $V_{\text{B}}^-$ bath (\textbf{f}). Panels \textbf{d} and \textbf{e} were obtained with gCCE-2. Labels mark the level anticrossings of the bath spins (bath-LAC), the GSLAC of the probed center (V$_{\text{B}}$-LAC), and the cross-relaxation resonances between the probed center and the bath spins (V$_{\text{B}}$-bath CR). In panel \textbf{f}, the bath $V_{\text{B}}^-$ centers are polarized with 90\% population in the $m_S = 0$ state, and the refocusing $\pi$ pulse acts on the probed center and flips a fraction $f = 0.439$ of the bath $V_{\text{B}}^-$ centers (strong-pulse limit, see text), thus the plotted quantity is the instantaneous diffusion time $T_{\text{ID}}$, see Eq.~(\ref{eq:TID}). \textbf{g-i} Magnetic field dependence of the stretching exponent $n$ of the decaying coherence function for the same baths. Shaded areas indicate the fitting uncertainty.}

    \label{fig:fig1}
\end{figure*}

For interactions between the same type of spin species, the ZFS is the same up to local inhomogeneities (e.g., due to strain), and the Zeeman interaction causes an identical energy splitting for all involved spins. This leads to the formation of degenerate subspaces, independent of the magnetic field (see energy levels highlighted in red in Figs.~\ref{fig:fig1}a-c), which facilitate spin flip-flop transitions even in the presence of weak dipolar interactions. Since these homo-spin interactions are primarily responsible for the spin dynamics of the bath, the bath Hamiltonian considered in the decoherence process can be simplified to
\begin{equation}
\begin{split}
H_{\text{bath}} \approx{}& H_{\text{nuc}} + H_{\text{spin-}1/2} + H_{\text{spin-}1} + H_{\text{VB-bath}} \\
&+ H_{\text{nuc}}^{\text{nuc}} + H_{\text{spin-}1/2}^{\text{spin-}1/2} + H_{\text{spin-}1}^{\text{spin-}1} + H_{\text{VB-bath}}^{\text{VB-bath}}.
\end{split}
\end{equation}

A common feature of all the abundant spin-1/2 defect species in hBN is that they consist only of light elements, thus spin-orbit interaction and related effects can be neglected. Therefore, one can safely assume that the $g$-tensor of these paramagnetic defects is isotropic and the $g$-factor is $ \approx 2$. This realization has an important consequence, namely that the different spin-1/2 electron spin species will not decouple from each other when a magnetic field is applied. Therefore, in our study, we consider a net spin-1/2 bath of various microscopic origins of concentration $\varrho$. For spin-1 defects, the situation is different, since the ZFS parameter is specific to the defect. Spin-1 defects of a different kind than the probed center form a bath that is decoupled from the $V_{\text{B}}^-$ center but can still evolve through its own flip-flop processes. We model such a bath with a representative ZFS parameter of $D_{\text{bath}} = 2$~GHz and refer to it as the spin-1 bath in the following. The $V_{\text{B}}^-$ bath, on the other hand, consists of spins identical to the probed center ($D_{\text{bath}} = D = 3.48$~GHz), which are driven by the same MW pulses. We therefore treat the spin-1 bath and the $V_{\text{B}}^-$ bath separately. The level structures of two-spin systems of the three bath types are depicted in Figs.~\ref{fig:fig1}a-c.

The coherence function of the central $V_{\text{B}}^-$ center can be written as
\begin{equation}
    \mathcal{L}(t) = \frac{\Tr \left[ \hat{\rho}(t) \left|0\right\rangle \! \! \left\langle -1\right| \right]}{\Tr \left[ \hat{\rho}(0) \left|0\right\rangle \! \! \left\langle -1\right| \right]},
\end{equation}
where $\hat{\rho}(t)$ is the density matrix of the coupled qubit-bath system. Within the CCE formalism~\cite{yang_quantum_2008,onizhuk_pycce_2021}, the coherence function can be expressed as a product
\begin{equation}
    \mathcal{L} = \mathcal{L}_{0} \mathcal{L}_{\text{nuclear}} \mathcal{L}_{\text{spin-}1/2} \mathcal{L}_{\text{spin-}1} \mathcal{L}_{\text{V}_{\text{B}}},
\end{equation}
where $\mathcal{L}_{0}$ accounts for dephasing due to external noise sources, while $\mathcal{L}_{\text{nuclear}}$, $\mathcal{L}_{\text{spin-}1/2}$, $\mathcal{L}_{\text{spin-}1}$, and $\mathcal{L}_{\text{V}_{\text{B}}}$ account for dephasing due to the nuclear spin bath, the spin-$1/2$ bath, the spin-$1$ bath, and the $V_{\text{B}}^-$ bath, respectively. We assume the nuclear contribution takes the form
\begin{equation}
    \mathcal{L}_{\text{nuclear}} = \mathcal{E}_{\text{EEM}}^{\text{nuc}}(t) \exp \left[ - \left(\frac{t}{T_2^{\text{nuc}}} \right)^{n_{\text{nuc}}} \right],
\end{equation}
where $\mathcal{E}_{\text{EEM}}^{\text{nuc}}(t)$ accounts for the electron spin echo envelope modulation (ESEEM) due to strongly coupled nuclear spins~\cite{tarkanyi_understanding_2026,lee_magnetic-field_2026}. Furthermore, we assume that the electron spin baths exhibit a simple stretched exponential decay with no envelope modulation (due to the weaker $H_{\text{int}}$ term in Eq.~(\ref{eq:fullH})), characterized by time constants $T_2^{\text{spin-}1/2}$, $T_2^{\text{spin-}1}$, and $T_2^{\text{V}_{\text{B}}}$ and exponents $n_{\text{spin-}1/2}$, $n_{\text{spin-}1}$, and $n_{\text{V}_{\text{B}}}$, respectively. In this case, the total coherence function can be written as
\begin{equation}\label{eq:cohall}
\begin{split}
\mathcal{L} ={}& \mathcal{L}_0 \mathcal{E}_{\text{EEM}}^{\text{nuc}}(t) \exp \biggl[ - \left(\frac{t}{T_2^{\text{nuc}}} \right)^{n_{\text{nuc}}} - \left(\frac{t}{T_2^{\text{spin-}1/2}} \right)^{n_{\text{spin-}1/2}} \\
&- \left(\frac{t}{T_2^{\text{spin-}1}} \right)^{n_{\text{spin-}1}} - \left(\frac{t}{T_2^{\text{V}_{\text{B}}}} \right)^{n_{\text{V}_{\text{B}}}} \biggr] \text{.}
\end{split}
\end{equation}

Note that one can only define a final $T_2$ time through the reciprocal summation formula, i.e.,
\begin{equation}\label{eq:recsum}
\begin{split}
\frac{1}{T_2} ={}& \frac{1}{T_2^{\text{ext}}} + \frac{1}{T_2^{\text{nuc}}} + \frac{1}{T_2^{\text{spin-}1/2}} \\
&+ \frac{1}{T_2^{\text{spin-}1}} + \frac{1}{T_2^{\text{V}_{\text{B}}}},
\end{split}
\end{equation}
only if all exponents are equal to one (i.e., $n_{\text{nuc}} = n_{\text{spin-}1/2} = n_{\text{spin-}1} = n_{\text{V}_{\text{B}}} = 1$). As we show below, the exponents of all electron spin baths turn out to be close to one. Therefore, the reciprocal summation rule holds to a good approximation for the electron spin baths, which considerably simplifies the estimation of the coherence time in realistic samples.

In the following, we study the individual $T_2^{\text{type}}$ coherence times separately to gain insight into the mechanisms governing decoherence.
To this end, we employ the generalized cluster-correlation expansion (gCCE) method~\cite{yang_quantum_2008,onizhuk_pycce_2021,onizhuk_probing_2021} with random sampling of the bath configurations and of the initial bath states~\cite{seo_quantum_2016,onizhuk_probing_2021,park_decoherence_2022}. For the spin-1/2 and spin-1 baths, we use the second-order expansion (gCCE-2), which captures the flip-flop dynamics of bath-spin pairs, and for the thickness dependence of the spin-1/2 bath the partition-based pCCE(2,5)~\cite{schatzle_spin_2024}, which accounts for strongly coupled spin clusters in quasi-two-dimensional layers. For the magnetic field, gCCE also captures the flip-flops between the probed center and the bath spins, which are essential near level anticrossings and cross-relaxation resonances. For the $V_{\text{B}}^-$ bath, we use the first-order expansion, i.e.\ gCCE-1, with varying initial bath polarization of the $m_S = 0$ state and consider both a Ramsey sequence, where the dephasing is caused by the static dipolar fields of the bath, and a Hahn-echo sequence, where the refocusing pulse acts both on the probed $V_{\text{B}}^-$ center and on the bath $V_{\text{B}}^-$ centers. In all simulations, the pulses are assumed to be ideal and instantaneous. We then fit a stretched exponential function, $\exp[-(t/T_2)^n]$, to the ensemble-averaged coherence functions to study the dependence of the coherence time $T_2^{\text{type}}$ and the exponent $n_{\text{type}}$ on parameters such as the magnetic field and the spin bath concentration, polarization of the $V_{\text{B}}^-$ bath, applied dynamical decoupling sequences, and sample thickness. Convergence with respect to the bath size and interaction cut-off distances is rigorously tested (see further details in the Methods section). Throughout this work, we use full-window fits to obtain the exponent of the decaying coherence time.

\subsection{Magnetic field dependence}
As a first set of numerical results, we study the magnetic field dependence of the dephasing induced by the spin-$1/2$, spin-$1$, and $V_{\text{B}}^-$ baths, shown in Figs.~\ref{fig:fig1}d-i. In contrast to the nuclear spin bath discussed in Refs.~\cite{tarkanyi_understanding_2026,lee_magnetic-field_2026}, we observe approximately no magnetic field dependence for spin-$1/2$ and spin-1 electron spin baths. For the spin-$1/2$ bath of $10^{19}$~cm$^{-3}$, $T_2$ varies by less than 2\% between 10 and 200~mT, apart from narrow regions around the resonances. At higher densities, these resonances broaden, and the variation outside them increases to about 10\% at $10^{20}$~cm$^{-3}$. This field independence is due to the formation of degenerate subspaces $\sum S_z = \mathrm{const}$ for spin species of the same kind, see Figs.~\ref{fig:fig1}a-b, which enable spin flip-flops between the bath spins and thus lead to magnetic noise.

This nearly field-independent behavior is, however, violated at specific magnetic field values, namely at level avoided-crossings (LACs) in the energy level structure and at cross-relaxation points, where a transition of the probed $V_{\text{B}}^-$ center becomes resonant with a transition of the bath spins. At LACs, the energy levels of the bath spins or of the probed center tend to cross, and the enhanced fluctuations, e.g.\ through the precession of the bath spins, increase the magnetic noise~\cite{onizhuk_probing_2021}. At cross-relaxation points, the dipolar coupling induces flip-flops between the probed center and the bath spins, which directly limit the lifetime and coherence time of the probed center. Both effects give rise to drops in the coherence time, which are captured by the gCCE method~\cite{onizhuk_probing_2021}, see Fig.~\ref{fig:fig1}. In our simulations, we observe bath LACs at $B=0$ for the spin-$1/2$ bath and at the GSLAC of the spin-1 bath spins at 71~mT, see Figs.~\ref{fig:fig1}d and e. Furthermore, all baths exhibit a pronounced dip at the GSLAC of the probed center at 124~mT, where the splitting of the qubit states vanishes, see Figs.~\ref{fig:fig1}d-f. For the spin-1/2 bath, cross-relaxation occurs when the $|0\rangle \leftrightarrow |-1\rangle$ transition energy of the probed center, $D - g\mu_{\text{B}}B$, equals the Zeeman energy of the bath spins, i.e.\ at $B = D/(2g\mu_{\text{B}}) \approx 62$~mT, which is half of the magnetic field corresponding to the GSLAC. At this resonance, $T_2$ drops in agreement with the cross-relaxation feature observed experimentally at $B_{\text{GSLAC}}/2$~\cite{haykal_decoherence_2022}. For the spin-1 bath, the resonance conditions $D - g\mu_{\text{B}}B = D_{\text{bath}} + g\mu_{\text{B}}B$ and $D - g\mu_{\text{B}}B = g\mu_{\text{B}}B - D_{\text{bath}}$ give rise to dips at $B = (D \mp D_{\text{bath}})/(2g\mu_{\text{B}}) \approx 26$ and 98~mT, see Fig.~\ref{fig:fig1}e. Since the positions of these resonances depend only on the ZFS parameters and the $g$-factors, coherence measurements as a function of the magnetic field can be used to identify the type of the paramagnetic bath.

For the $V_{\text{B}}^-$ bath, we observe a similar, dominantly magnetic-field-independent behaviour, see Fig.~\ref{fig:fig1}f, however, for a different reason. Since the refocusing pulses drive all $V_{\text{B}}^-$ centers of the bath, no phase cancellation occurs and the inhomogeneous phase shift from the surrounding $V_{\text{B}}^-$ bath accumulates. This process is governed by the $\hat{S}_z \hat{\mathcal{S}}_z$ secular term of the dipole-dipole interaction between the probed and the bath $V_{\text{B}}^-$ centers, which is active in subspaces of mutually non-vanishing spin-$z$ expectation values, i.e.\ $\left\langle \hat{S}_z \right\rangle_{\text{probe}} \neq 0$ and $\left\langle \hat{\mathcal{S}}_z \right\rangle_{\text{bath}} \neq 0$, see Fig.~\ref{fig:fig1}c. In general, an external magnetic field parallel to the $c \parallel z$ axis does not induce state mixing, thus this condition is not affected. An exception is the GSLAC, where the off-diagonal terms of the spin Hamiltonian mix the $m_S$ states.

Experimentally, similar Hahn-echo coherence times of 46 to 100~ns have been reported at magnetic fields between 0 and 25~mT~\cite{liu_coherent_2022,haykal_decoherence_2022,ramsay_coherence_2023,gong_coherent_2023}, suggesting that in those measurements, magnetic noise related to paramagnetic defects (presumably a spin-$1/2$ bath) limited the coherence time. Indeed, the reported values fall below the theoretical limits~\cite{lee_magnetic-field_2026, tarkanyi_understanding_2026}, which clearly indicates the presence of magnetic noise sources other than the nuclear spin bath. Accordingly, Haykal \textit{et al.} attributed the shorter than predicted coherence times to electron spin impurities~\cite{haykal_decoherence_2022}, and cross-relaxation between $V_{\text{B}}^-$ centers and spin-$1/2$ carbon-related defects has been observed directly~\cite{scholten_multi-species_2024}.

We also analyze the behavior of the stretching exponent $n$ associated with the decaying coherence function $\mathcal{L}(t)$. As shown in Figs.~\ref{fig:fig1}g-i, the exponent $n$ exhibits a weak dependence on the external magnetic field across the investigated range for all baths, except near the level anticrossings. This exponent reveals important information regarding the nature and temporal correlations of the magnetic noise. Our simulations yield exponents of $n \approx 1.07$ to $0.99$ for the spin-$1/2$ bath and $n \approx 1.02$ to $0.89$ for the spin-1 bath at fields away from the LACs, with slightly smaller values at higher densities. Accordingly, the coherence decays close to a simple exponential. This is in line with the Lorentzian-like distribution of the dipolar fields in a dilute random spin ensemble~\cite{klauder_spectral_1962,salikhov_theory_1981}, where a few strongly coupled proximal spins and a vast majority of weakly coupled distant spins contribute to the dephasing on all time scales. We note that, for obtaining the right exponent, bath state averaging was of crucial importance, see Methods for numerical details. Since the bath-bath and bath-central spin couplings are of similar strength in an electron spin bath, bath-state sampling is required to account for the static fields of the surrounding bath spins, which detune and suppress the flip-flops of the bath-spin pairs. This effect is most noticeable in the exponent of the decaying coherence function, which is 1.8 without bath sampling and $\approx1$ when taking the random bath states into account. For the instantaneous diffusion, we also obtain $n \approx 1.03$ to $0.93$, see Fig.~\ref{fig:fig1}i. The exponents, however, exhibit deviations from their average value at $B=0$ for the spin-$1/2$ bath, at the GSLAC for the spin-$1$ and $V_{\text{B}}^-$ baths, and at the cross-relaxation resonances. This is caused by the activation of additional coupling terms by the reduced energy gaps that accelerate the bath dynamics and modify the temporal correlations of the magnetic noise.

\subsection{Concentration dependence and universal scaling}
\begin{figure*}[t]
    \centering
    \includegraphics[width=\textwidth]{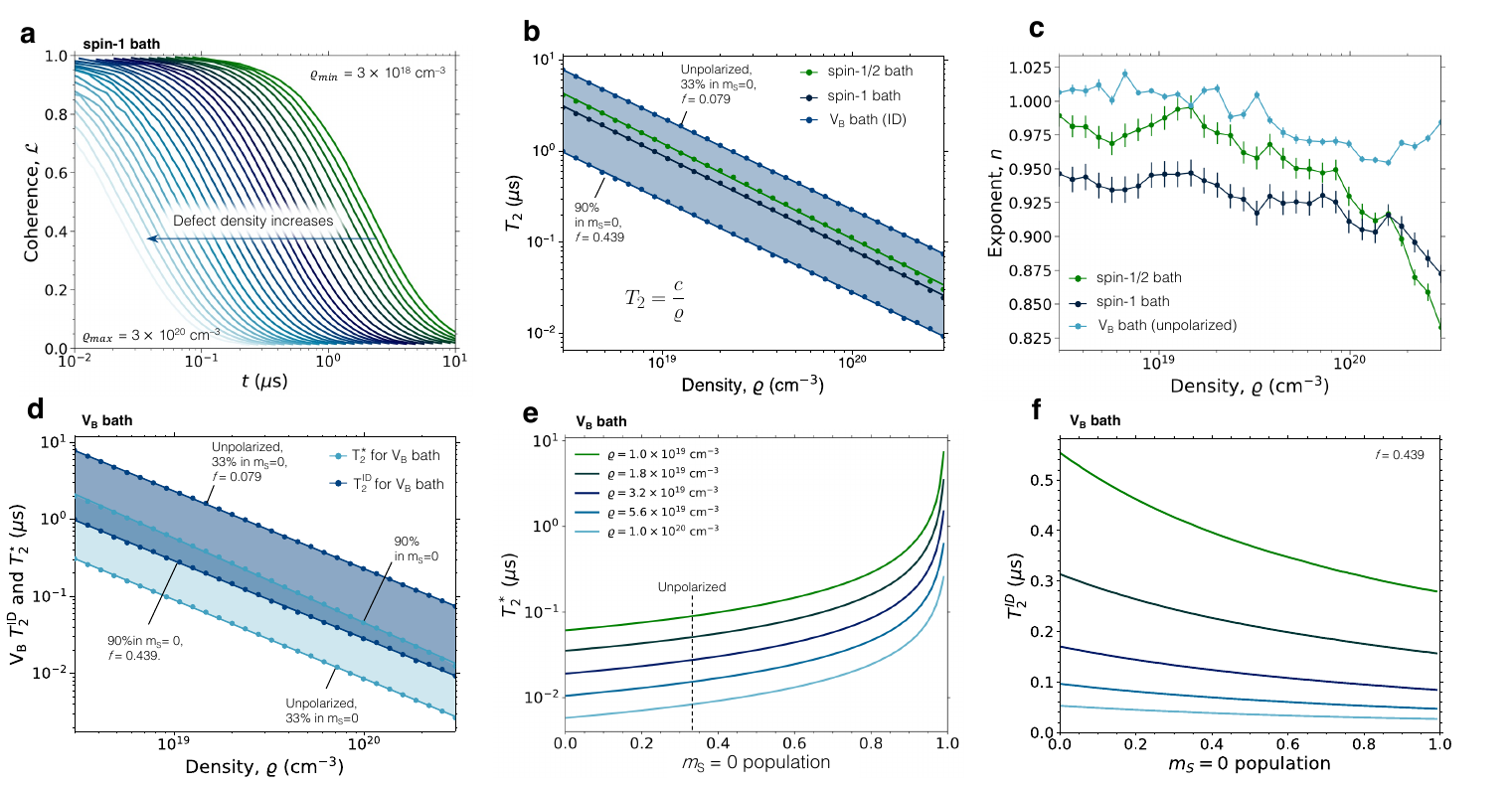}
    \caption{ Concentration and polarization dependence of the coherence time of the $V_{\text{B}}^-$ center at $B = 20$~mT. \textbf{a} Hahn-echo coherence functions in a spin-1 bath for 30 densities logarithmically distributed between $\varrho_{\text{min}} = 3 \times 10^{18}$~cm$^{-3}$ and $\varrho_{\text{max}} = 3 \times 10^{20}$~cm$^{-3}$. \textbf{b} Hahn-echo coherence time as a function of the bath density for the spin-1/2 bath, the spin-1 bath, and the $V_{\text{B}}^-$ bath. Solid lines show fits of $T_2 = c/\varrho$. For the $V_{\text{B}}^-$ bath, the instantaneous diffusion time $T_{\text{ID}}$ is shown for two limiting cases: an unpolarized bath with equal populations of $1/3$ in each $m_S$ sublevel and a flipped fraction of $f = 0.079$ (weak, selective pulses), and a bath with 90\% population in $m_S=0$ and $f = 0.439$ (strong pulses). The shaded area indicates the range in between. \textbf{c} Exponent $n$ of the decaying coherence function as a function of the density for the spin-1/2, spin-1, and unpolarized $V_{\text{B}}^-$ baths. Error bars indicate the fitting error. \textbf{d} Comparison of the instantaneous diffusion time $T_{\text{ID}}$ (dark shaded area) and the free-induction dephasing time $T_2^*$ (light shaded area) of the $V_{\text{B}}^-$ bath. \textbf{e} Free-induction dephasing time of a probe $V_{\text{B}}^-$ center in a $V_{\text{B}}^-$ bath as a function of the $m_S=0$ population $p_0$ of the bath spins for five bath densities. $p_0 = 1/3$ corresponds to the unpolarized bath (dashed line), while $p_0 = 0$ corresponds to a bath fully populated in the $m_S = \pm 1$ states. \textbf{f} Instantaneous diffusion time as a function of $p_0$ for the same densities and $f = 0.439$.}

    \label{fig:fig2}
\end{figure*}

As Figs.~\ref{fig:fig1}d-f already demonstrated, the coherence time exhibits a significant concentration dependence for all electron spin baths. To study this in more detail, we investigate the bath-spin density dependence of the coherence function in Fig.~\ref{fig:fig2}a over two orders of magnitude, from $3 \times 10^{18}$ to $3 \times 10^{20}$~cm$^{-3}$, at $B = 20$~mT. As can be seen, the coherence function decays faster with increasing defect concentration, while its shape remains nearly unchanged, i.e., the curves are shifted along the logarithmic time axis. We extracted the density dependence of the coherence time and the exponent in Fig.~\ref{fig:fig2}b and c for the spin-1/2, spin-1, and $V_{\text{B}}^-$ baths.

As can be seen, the coherence time follows a simple reciprocal dependence on the bath-spin density as
\begin{equation} \label{eq:T2rho}
    T_2 (\varrho_{\text{type}}) = \frac{c_{\text{type}}}{\varrho_{\text{type}}},
\end{equation}
where $\varrho_{\text{type}}$ with $\text{type} \in \left\lbrace \text{spin-1/2, spin-1} \right\rbrace$ is the density of the spin-1/2 and spin-1 paramagnetic defects, and the proportionality factors are $c_{\text{spin-1/2}} = $ $1.15$$~\mu\text{s} \times 10^{19}$~cm$^{-3}$ and $c_{\text{spin-1}} = 0.86$$~\mu\text{s} \times 10^{19}$~cm$^{-3}$. Expressed in units of the boron-site density of hBN, these values correspond to $T_2 \approx 210~\mu\text{s} \cdot \text{ppm} / \varrho_{\text{spin-1/2}}$ and $T_2 \approx 155~\mu\text{s} \cdot \text{ppm} / \varrho_{\text{spin-1}}$. Note that the exponent of minus one fits the points obtained from the simulations. When fitted with a linear function on the log-log scale, the slopes are $-1.05$ and $-1.04$ (the provided $c_{\textrm{type}}$ values obtained with $n=1$). The simple reciprocal relation between the coherence time and the density follows from the scale invariance of the spin bath. Rescaling the distances by $\lambda$ scales the density as well as the dipolar coupling strength by the same $\lambda^{-3}$ factor. Since density and coupling strength are proportional and the coherence time is inversely proportional to the coupling strength, given that the distribution of the distances are the same up to the $\lambda$ scaling factor, the coherence time is inversely proportional to the density.

The shorter coherence time in the spin-1 bath can be attributed to the difference in the magnitude of the transition matrix elements governing the spin flip-flops. Specifically, the spin-$1/2$ matrix element is $\langle +1/2 | S_+ | -1/2 \rangle = 1$, whereas the corresponding transition involving the $|0\rangle$ state in the spin-$1$ system is stronger, with $\langle \pm 1 | S_{\pm} | 0 \rangle = \sqrt{2}$. This larger effective coupling accelerates the internal dynamics of the spin bath and shortens the correlation time of the magnetic fluctuations, which reduces the coherence time. The observed ratio of $c_{\textrm{spin-1}}/c_{\textrm{spin-1/2}} = 0.75$ is close to $1/\sqrt{2} \approx 0.71$.

It is instructive to compare our results with the nitrogen-vacancy (NV) center in diamond, whose coherence in nitrogen-rich samples is limited by the spin-1/2 bath of substitutional nitrogen (P1) centers. Experiments reported $T_2 \approx 160\pm12 ~\mu\text{s} \cdot \text{ppm} / [\text{N}]$~\cite{bauch_decoherence_2020}, which corresponds to $c \approx 2.8~\mu\text{s} \times 10^{19}$~cm$^{-3}$ in diamond. This value is of the same order of magnitude as our $c_{\text{spin-1/2}}$. The somewhat longer coherence time in diamond is expected, since the hyperfine interaction with the $^{14}$N nucleus splits the P1 spectrum into several lines, which suppresses flip-flops between P1 centers in different hyperfine states and thus slows down the bath dynamics~\cite{bauch_decoherence_2020,park_decoherence_2022}. A similar universal inverse scaling of $T_2$ with the emitter density was observed for silicon vacancy ensembles in SiC~\cite{kasper_influence_2020}.

Considering the exponent of the decaying coherence function, see Fig.~\ref{fig:fig2}c, we see that the exponents scatter around the values of $n \approx 0.98$ and $n \approx 0.94$ for spin-1/2 and spin-1 electron spin baths, respectively, at low densities, and they decrease to 0.83 and 0.87 at $3 \times 10^{20}$~cm$^{-3}$. For the instantaneous diffusion in the unpolarized $V_{\text{B}}^-$ bath, the exponent remains close to one ($n \approx 0.96$ to $1.02$) over the whole density range considered. At the highest densities, where the couplings of the closest pairs approach the energy gaps of the central spin, the secular approximation and the universal reciprocal scaling law start to break down. The scatter of the exponents is expected to be due to the finite number of configurations (500 random baths) considered in our simulation to obtain the ensemble-averaged coherence functions as well as to the sensitivity of the fitted exponent to the time window. The values of the exponent close to one indicate that the coherence decay in a three-dimensional dilute electron spin bath is nearly exponential. This stability suggests that while the absolute decoherence rate scales inversely with concentration, the fundamental nature of the bath dynamics and the correlation time of the magnetic noise remain structurally invariant.

\subsection{Polarization of the $V_{\text{B}}^-$ bath and instantaneous diffusion}
Next, we discuss the special case of the $V_{\text{B}}^-$ bath. In contrast to the other baths, the bath $V_{\text{B}}^-$ centers are optically pumped and driven by the MW pulses together with the probed center. As a first step, we consider the dephasing caused by the static dipolar fields of the bath $V_{\text{B}}^-$ centers in the absence of refocusing pulses, i.e., in a Ramsey (free induction decay) experiment. In this case, a bath $V_{\text{B}}^-$ center in state $m_S$ shifts the $|0\rangle \leftrightarrow |-1\rangle$ transition frequency of the probed center by $J_j m_S$, where $J_j = \kappa (1-3\cos^2\theta_j)/r_j^3$ is the secular dipolar coupling, $r_j$ is the distance, $\theta_j$ is the angle between the distance vector and the $c$-axis, and $\kappa = \mu_0 g^2 \mu_{\text{B}}^2 / (4 \pi \hbar) $. Bath spins in the $m_S = 0$ state do not contribute to the dephasing. Accordingly, the free-induction dephasing time strongly depends on the population $p_0$ of the $m_S = 0$ state of the bath spins, which we treat as a free parameter.

The free-induction dephasing time of the $V_{\text{B}}^-$ bath is depicted in Figs.~\ref{fig:fig2}d and e. In Fig.~\ref{fig:fig2}d, it follows the same reciprocal density dependence as the other baths. For the unpolarized bath, we obtain $c_{\text{V}_{\text{B}}}^* = 0.087~\mu\text{s} \times 10^{19}$~cm$^{-3}$, i.e., an order of magnitude shorter dephasing time than the Hahn-echo coherence time in the spin-1/2 and spin-1 baths. For $p_0 = 0.9$, the dephasing time increases by a factor of 6.5 at low densities, while the decay becomes slightly stretched, $n \approx 0.78$ to $0.95$. We attribute the stretching to second-order energy shifts caused by the transverse components of the dipolar coupling, which mix the $m_S$ states of the bath spins. These shifts scale as $r^{-6}$ and thus lead to a decay of the form $\exp[-(t/\tau)^{1/2}]$ in a dilute bath. Their relative importance increases with the density, since the couplings of the closest pairs approach the ZFS, and with $p_0$ also, since the bath spins in $m_S = 0$ do not contribute to the first-order dephasing. Indeed, for $p_0 = 0.99$, we obtain $n \approx 0.5$. As shown in Fig.~\ref{fig:fig2}e, the dephasing time increases monotonically with $p_0$ and diverges as $p_0 \rightarrow 1$, where the bath spins do not produce any static field.

These results can be understood in terms of a simple analytical model. Averaging the product of the single-spin phase factors over random positions of a dilute bath, one obtains
\begin{equation}\label{eq:FID}
\begin{split}
\mathcal{L}_{\text{V}_{\text{B}}}^{\text{FID}}(t) &= \exp \left[ - (1-p_0) \varrho \int d^3 r \left( 1 - \cos J(\mathbf{r}) t \right) \right] \\
&= \exp \left[ - \frac{t}{T_{2,\text{V}_{\text{B}}}^*} \right],
\end{split}
\end{equation}
which is a simple exponential decay~\cite{klauder_spectral_1962,salikhov_theory_1981} with
\begin{equation}\label{eq:T2star}
\begin{split}
\frac{1}{T_{2,\text{V}_{\text{B}}}^*} &= \frac{8 \pi^2}{9 \sqrt{3}} \kappa (1-p_0) \varrho, \\
T_{2,\text{V}_{\text{B}}}^* &\approx \frac{0.060~\mu\text{s}}{1-p_0} \times \frac{10^{19}~\text{cm}^{-3}}{\varrho}.
\end{split}
\end{equation}
This expression closely matches the CCE results without any fitting parameter.
Thus Eq.~(\ref{eq:T2star}) determines the contribution of the $V_{\text{B}}^-$ ensemble to the (Ramsey) dephasing time and to the inhomogeneous ODMR linewidth.

In a Hahn-echo or multi-pulse experiment, however, the situation is different. A $\pi$ pulse resonant with the $|0\rangle \leftrightarrow |-1\rangle$ transition swaps the $m_S = 0$ and $m_S = -1$ states of all $V_{\text{B}}^-$ centers within the excitation bandwidth, while it leaves the $m_S = +1$ state unchanged. For a bath spin initially in $m_S = 0$, on the other hand, the probed center accumulates no phase before the pulse and a phase of $J_j t/2$ after the pulse, since the bath spin is flipped to $m_S = -1$. Similarly, a bath spin initially in $m_S = -1$ leads to a phase of $-J_j t/2$. These phases do not cancel, and they remain the same for any number of pulses, since the relevant part of the interaction is invariant under the joint flip of the two spins. This is the instantaneous diffusion mechanism known from pulsed electron paramagnetic resonance~\cite{klauder_spectral_1962,salikhov_theory_1981,schweiger_principles_2001,tyryshkin_electron_2012}. Repeating the averaging of Eq.~(\ref{eq:FID}) with a population of $(1+p_0)/2$ for the driven $\left\lbrace 0, -1 \right\rbrace$ subspace of the bath and with a coupling of $J/2$, which accounts for the fact that each flipped bath spin spends half of the evolution time in the $m_S = 0$ state, where it does not shift the frequency of the probed center, we obtain the instantaneous diffusion time
\begin{equation}\label{eq:TID}
\begin{split}
\frac{1}{T_{\text{ID}}} &= \frac{2 \pi^2}{9 \sqrt{3}} \kappa f (1+p_0) \varrho, \\
T_{\text{ID}} &\approx \frac{0.24~\mu\text{s}}{f (1+p_0)} \times \frac{10^{19}~\text{cm}^{-3}}{\varrho},
\end{split}
\end{equation}
where $0 < f \leq 1$ is the fraction of the bath $V_{\text{B}}^-$ centers flipped by the refocusing pulses. Since the static fields of the non-flipped bath spins are refocused, only the flipped bath spins contribute, and $T_{\text{ID}}$ depends on the density of the flipped spins $f \times \varrho$. In the experiments, $f < 1$ since the ODMR line of the ensemble is split and broadened by the hyperfine interaction with the neighboring nuclei, while a $\pi$ pulse of Rabi frequency $\Omega$ is typically resonant with one of the hyperfine lines. In general, the drive flips a bath $V_{\text{B}}^-$ centers of detuning $\delta$ only with the probability
\begin{equation} \label{eq:Pflip}
P(\delta) = \frac{\Omega^2}{\Omega^2+\delta^2} \sin^2 \left( \frac{\pi}{2} \sqrt{1+\frac{\delta^2}{\Omega^2}} \right).
\end{equation}
The fraction $f$ of flipped $V_{\text{B}}^-$ centers is the average of $P(\delta)$ over the ODMR line shape of the bath. For isotopically engineered h$^{10}$B$^{15}$N, the ODMR line consists of four hyperfine lines with relative intensities of 1:3:3:1, separated by $A_{\text{N}} = 63.7$~MHz, each with a full width at half maximum of $\approx 42$~MHz~\cite{tibiassy_coherent_2026}. Assuming Gaussian lines and pulses resonant with one of the inner hyperfine lines, we obtain $f = 0.079$ for $\Omega = 5$~MHz and $f = 0.439$ for $\Omega = 50$~MHz. Even for strong pulses, $f$ remains below 1/2, since the other hyperfine lines are only weakly excited. In the following, we consider $f = 0.079$ and $f = 0.439$ as the lower and upper limits representative of typical experimental conditions. For hBN of natural isotope composition, the ODMR line is broader, which leads to even smaller values of $f$. To verify Eq.~(\ref{eq:TID}), we carried out CCE-1 simulations in which the refocusing $\pi$ pulse acts on the probed center and on all ($f=1$) of the bath $V_{\text{B}}^-$ centers and scaled the obtained dephasing rate by $f$ (see Methods). The simulated instantaneous diffusion times, see Figs.~\ref{fig:fig1}f, \ref{fig:fig2}b, \ref{fig:fig2}d, and \ref{fig:fig2}f, follow Eq.~(\ref{eq:TID}) with high accuracy, i.e.\ within 5\% for all densities up to $10^{20}$~cm$^{-3}$ and all polarizations. In contrast to the free-induction decay, the echo decay remains exponential, $n \approx 1$, for all polarizations.

Eq.~(\ref{eq:TID}) has three important consequences. First, the instantaneous diffusion does not depend on the number of refocusing pulses, thus it cannot be suppressed by CPMG or XY-N sequences, in agreement with the experimental observations of Ref.~\cite{gong_coherent_2023}. Its suppression requires sequences that engineer the many-body Hamiltonian of the driven ensemble~\cite{choi_robust_2020,gong_coherent_2023}, or weak, selective pulses that reduce the flipped fraction $f$, which in turn however may lower the ODMR contrast. Second, in contrast to the Ramsey dephasing time, the echo coherence time is only weakly affected by the optical polarization, and polarization into $m_S = 0$ even slightly shortens $T_{\text{ID}}$, see Fig.~\ref{fig:fig2}f, since it increases the number of bath spins flipped by the pulses. Third, for an unpolarized bath and with strong pulses, $T_{\text{ID}}$ is about three times shorter than $T_2$ caused by the same density of spin-1/2 defects, while with weak, selective pulses it becomes comparable to or longer than that. Therefore, under typical strong-pulse conditions, the $V_{\text{B}}^-$ ensemble is, per unit density, the most harmful electron spin bath for the coherence of the $V_{\text{B}}^-$ center, and in contrast to the other baths, its effect cannot be reduced by dynamical decoupling.

\subsection{Effect of dynamic decoupling pulse sequences}
Next, we study how dynamical decoupling extends the coherence time in the spin-1/2 and spin-1 baths. We consider the Carr-\allowbreak Purcell-\allowbreak Meiboom-\allowbreak Gill (CPMG) sequence~\cite{carr_effects_1954,meiboom_modified_1958}, in which $N$ $\pi$ pulses are applied at times $t/(2N)$, $3t/(2N)$, \ldots, $(2N-1)t/(2N)$, where $t$ is the total evolution time. $N=1$ corresponds to the Hahn echo, and $T_2$ refers to the total evolution time throughout this work. We assume ideal, instantaneous pulses and neglect pulse errors. For ideal pulses, the XY-N family of sequences~\cite{gullion_new_1990}, which use the same pulse timing with alternating rotation axes, yields numerically identical coherence functions, thus our results apply to XY-4, XY-8, and XY-16 sequences with the same number of pulses as well. In experiments, the XY-N sequences are more robust against pulse errors, which may become important for large $N$.

\begin{figure*}[t]
    \centering
    \includegraphics[width=0.8\textwidth]{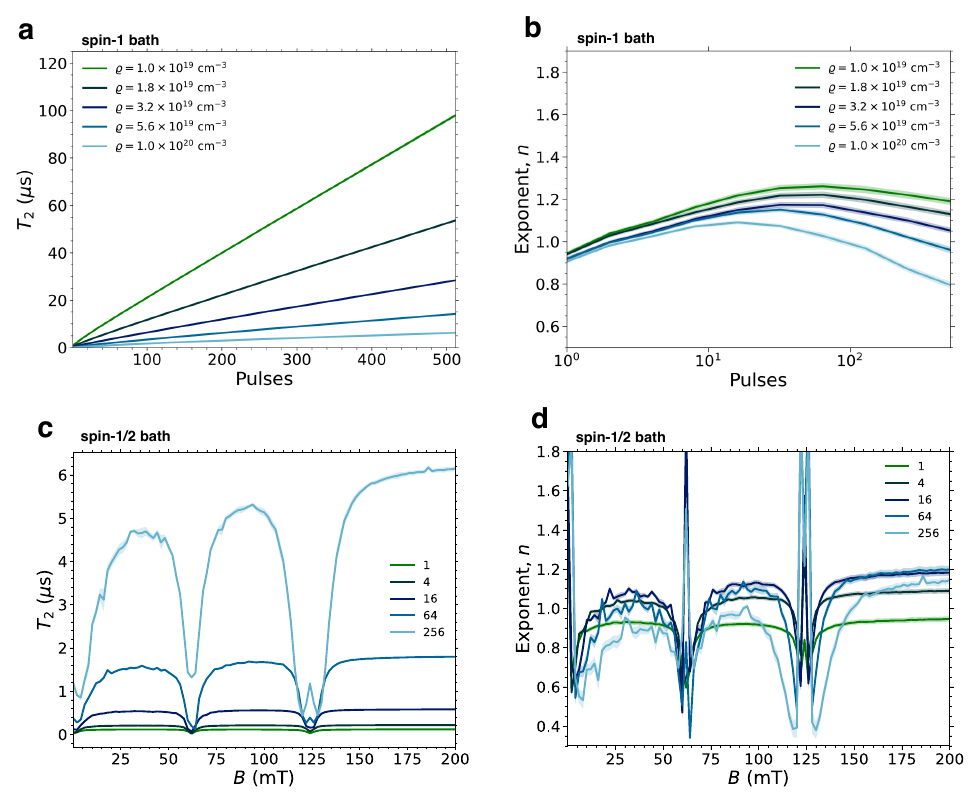}
    \caption{ Effect of CPMG dynamical decoupling on the coherence of the $V_{\text{B}}^-$ center. \textbf{a} Coherence time as a function of the number of $\pi$ pulses in a spin-1 bath for five densities between $10^{19}$ and $10^{20}$~cm$^{-3}$ at $B = 20$~mT. \textbf{b} Exponent of the decaying coherence function as a function of the number of $\pi$ pulses in a spin-1 bath for the same densities. Shaded areas indicate the fitting uncertainty. Panels \textbf{a} and \textbf{b} were obtained with conventional CCE-2. \textbf{c} Magnetic field dependence of the coherence time in a spin-1/2 bath of density $10^{20}$~cm$^{-3}$ for CPMG sequences of different number of $\pi$ pulses, obtained with gCCE-2. The results for the spin-1/2 bath in panels \textbf{a} and \textbf{b} are similar and are discussed in the text.}

    \label{fig:fig3}
\end{figure*}

Fig.~\ref{fig:fig3}a shows that the coherence time increases rapidly with the number of pulses. In the spin-1 bath, $T_2$ increases from 0.87 to 98~$\mu$s at $10^{19}$~cm$^{-3}$ and from 0.082 to 6.3~$\mu$s at $10^{20}$~cm$^{-3}$ when $N$ is increased from 1 to 512. In the spin-1/2 bath (not shown), the corresponding values are 1.20 to 128~$\mu$s and 0.111 to 7.4~$\mu$s, respectively. Remarkably, the relative gain $g(N) = T_2(N)/T_2(1)$ is the same for the spin-1/2 and spin-1 baths and for all densities, provided that the magnetic field is large enough (see below).
We find that the gain can be accurately described by the simple formula
\begin{equation} \label{eq:gN}
g(N) = \frac{T_2(N)}{T_2(1)} \approx 1 + 0.31 \, (N-1)^{0.94},
\end{equation}
with nearly identical fit parameters for the two baths. The local (power-law) exponent of the pulse-number dependence of the coherence time, i.e.\ the slope of $\ln T_2$ versus $\ln N$ curve, increases from about 0.5 for $N \leq 8$ to about 0.95 for several hundred pulses. Accordingly, for a large number of pulses, the gain is considerably larger than predicted by the $N^{2/3}$ scaling often assumed for a slowly fluctuating Gaussian noise~\cite{delange_universal_2010}.

The efficiency of decoupling, however, depends on the magnetic field, as shown in Fig.~\ref{fig:fig3}c for a density of $10^{20}$~cm$^{-3}$. For the spin-1/2 bath, the field required to reach 90\% of the high-field coherence time increases with the number of pulses from 11~mT for $N = 1$ to 57~mT for $N = 256$, which can be approximated by $B_{90} \approx 11~\text{mT} \times N^{0.3}$. The reason for this is that dynamical decoupling efficiently suppresses the slow flip-flop noise, while the faster noise caused by the central-spin-induced precession of the bath spins, which is suppressed only by the Zeeman energy of the bath spins, becomes more important. As a consequence, at $B = 20$~mT and $10^{20}$~cm$^{-3}$ the gain is reduced, e.g.\ $g(512) \approx$ 77 in the spin-1 bath of Fig.~\ref{fig:fig3}a and 65 in the spin-1/2 bath instead of 108. Since the central-spin-induced precession is governed by the density-dependent dipolar couplings, the required field is smaller for lower densities. For the spin-1 bath, the low-field limitation is weaker, since the ZFS of the bath spins suppresses the precession, but the dip around the GSLAC of the bath spins considerably broadens with increasing $N$ (not shown).

The exponent of the decaying coherence function moderately depends on the number of pulses, see Fig.~\ref{fig:fig3}b. For the spin-1 bath at $10^{19}$~cm$^{-3}$, it increases from 0.94 for the Hahn echo to about 1.26 at $N = 64$, and decreases slightly to 1.19 at $N=512$. For the spin-1/2 bath (not shown), we obtain a very similar trend. At the highest density, the decrease of the exponent at large $N$ is stronger, which we attribute to the insufficient magnetic field to suppress precession of the bath spins. Overall, the exponents remain between 0.9 and 1.3, thus the coherence decay remains close to a simple exponential under dynamical decoupling as well.

Finally, we emphasize that the CPMG and XY-N sequences do not suppress the instantaneous diffusion caused by the $V_{\text{B}}^-$ ensemble, see Eq.~(\ref{eq:TID}). In samples containing a dense $V_{\text{B}}^-$ ensemble, the achievable coherence time under dynamical decoupling is therefore capped by $T_{\text{ID}}$, irrespective of the number of pulses.

\subsection{Dependence on sample thickness}
\begin{figure*}[t]
    \centering
    \includegraphics[width=\textwidth]{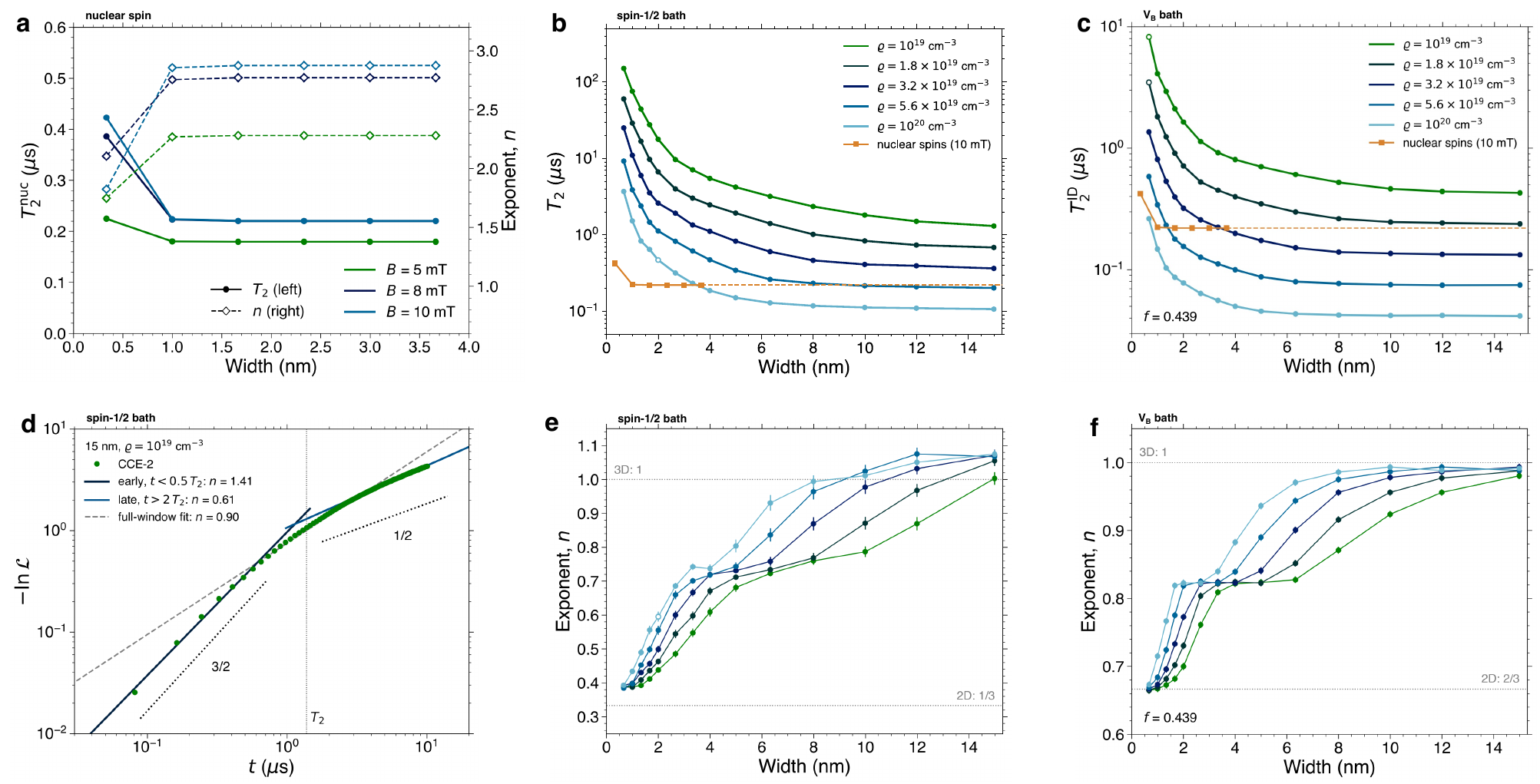}
    \caption{ Sample thickness dependence of the coherence of the $V_{\text{B}}^-$ center located in the middle of an hBN slab. \textbf{a} Hahn-echo coherence time $T_2^{\text{nuc}}$ (left axis, solid lines and filled circles) and stretch exponent $n$ (right axis, dashed lines and open diamonds) in the nuclear spin bath at $B = 5$, 8, and 10~mT as a function of the slab thickness, obtained with gCCE-3 by fitting the upper envelope of the ESEEM-modulated coherence function~\cite{clua-provost_spin_2026}. \textbf{b} Hahn-echo coherence time in a spin-1/2 bath for five densities at $B = 20$~mT obtained with pCCE(2,5), see Methods. The orange curve shows the nuclear-spin-limited $T_2^{\text{nuc}}$ at 10~mT from panel \textbf{a}, continued by a dashed line beyond 11 layers, where it is saturated. \textbf{c} Instantaneous diffusion time $T_{\text{ID}}$ of the $V_{\text{B}}^-$ bath ($p_0 = 1/3$, $f = 0.439$) for the same densities and the nuclear-spin limit at 10~mT. \textbf{d} $-\ln\mathcal{L}$ as a function of time on a log-log scale for the spin-1/2 bath of $10^{19}$~cm$^{-3}$ in a 15-nm-thick slab (gCCE-2). Straight lines are fits to the early ($t < 0.5\,T_2$) and late ($t > 2\,T_2$) parts of the decay, and the gray dashed line is the stretched exponential fitted over the full time window. The dotted lines indicate the slopes $3/2$ and $1/2$ predicted for the early and late Hahn-echo decay in three dimensions~\cite{davis_probing_2023}. \textbf{e} Full-window exponent $n$ of the spin-1/2 bath as a function of the thickness for the densities of panel \textbf{b}. Horizontal lines mark the bulk value $n \approx 1$ and the late-time two-dimensional limit $n = 1/3$. \textbf{f} Exponent of the instantaneous diffusion decay as a function of the thickness for the parameters of panel \textbf{c} ($p_0 = 1/3$, $f = 0.439$). Horizontal lines mark the three- and two-dimensional limits, $n = 1$ and $2/3$, for quasi-static couplings. Error bars indicate the fitting uncertainty. Open symbols indicate estimated values: in panel \textbf{b}, the $K = 5$ correction was extrapolated from $K = 4$, and in panels \textbf{c} and \textbf{f}, the two-dimensional scaling law was used, see Methods.}

    \label{fig:fig4}
\end{figure*}

Through exfoliation techniques, $V_{\text{B}}^-$ center-containing hBN samples with various thicknesses can be created, ranging from bulk to few-nanometer-thick layers~\cite{Durand-2023}. Consequently, the spin bath surrounding the $V_{\text{B}}^-$ center can exhibit different dimensionalities, from quasi-2D to 3D. This can have a significant influence on the distribution of inter-bath interaction strengths, which may alter the dynamics of the magnetic noise sources and the amplitude of the fluctuations. To reveal these effects, we study the thickness dependence of the magnetic noise arising from nuclear spins, spin-1/2 electron spin impurities, and the instantaneous diffusion caused by the $V_{\text{B}}^-$ ensemble, see Fig.~\ref{fig:fig4}. For simplicity, we assume that the probed $V_{\text{B}}^-$ center is located in the middle of the samples investigated at equal distance from the bottom and top surfaces.

We start with the case of the densest spin environment in hBN, the nuclear spins. While this magnetic noise is inevitable, the volume of the sample incorporating the relevant interaction is limited by the spatial extension of the wavefunction through the Fermi contact term and the weak electron-nuclear dipole-dipole interaction. According to Ref.~\cite{tarkanyi_understanding_2026}, nuclear spins farther than $r_{\text{bath}} \approx 1.1$~nm from the $V_{\text{B}}^-$ center do not contribute noticeably to the decoherence at low magnetic fields. Removing the layers beyond this distance therefore does not influence the nuclear spin bath-induced magnetic noise, i.e.\ for $d_{\text{hBN}} > 2r_{\text{bath}} \approx 2.2$~nm. Fig.~\ref{fig:fig4}a shows that the nuclear noise is in fact unchanged down to three layers. Both the coherence time and the stretch exponent are independent of the thickness for $n_{\text{L}} \geq 3$ layers. In the monolayer, $T_2^{\text{nuc}}$ increases by a factor of 1.25 to 1.9 at 5 and 10~mT, and the decay becomes less compressed, $n \approx 1.8$ to $2.1$ instead of 2.3 to 2.9, see Fig.~\ref{fig:fig4}a. This is understandable as the dominant nuclear spin magnetic noise source is the boron atoms above and below the layer of the $V_{\text{B}}^-$ center at low magnetic fields~\cite{tarkanyi_understanding_2026}, which can precess due to the interaction with the electron spin of the $V_{\text{B}}^-$ center. Due to symmetry reasons, such precession is completely absent for coplanar nuclear spins, thus when the layer above and below the $V_{\text{B}}^-$ center are removed, the coherence time increases, and only the slower flip-flops of coplanar nuclear spin pairs remain. This means that the nuclear magnetic noise of hBN can be suppressed in free-standing single-layer hBN and potentially in graphite-single-layer hBN-graphite heterostructures if the presence of the graphite/graphene does not alter significantly the properties of the $V_{\text{B}}^-$ center.

These findings agree with the recent generalized CCE study of Fl\'orez and Su\'arez Morell~\cite{florez_tuning_2026}, who also found that the bulk limit is reached at three layers and that $T_2$ increases in the monolayer. Their larger monolayer enhancement for h$^{11}$B$^{15}$N, from 199 to 653~ns at 10~mT, i.e. a factor of 3.3 instead of 1.9, can be attributed to the different isotope composition and to the different treatment of the strongly coupled first-shell nitrogen nuclei, which are included in an extended central-spin block in Ref.~\cite{florez_tuning_2026}.

The electron spin baths are affected at much larger thicknesses. Since CCE-2 is inaccurate for the strongly coupled spin pairs of quasi-two-dimensional dipolar baths~\cite{schatzle_spin_2024}, the thickness dependence of the spin-1/2 bath was obtained with the partition CCE2, with partitions of up to $K = 5$ spins (pCCE(2,$K$), see Methods). As can be seen in Fig.~\ref{fig:fig4}b, the Hahn-echo coherence time increases monotonically with decreasing thickness, by a factor of 35 at $10^{20}$~cm$^{-3}$ and by a factor of 115 at $10^{19}$~cm$^{-3}$ going from 15~nm sample thicknesses to bilayer hBN. Owing to the scale invariance of the dilute dipolar bath, $T_2 \varrho$ depends only on the ratio of the thickness and the average inter-spin distance, $d\varrho^{1/3}$, and all data of Fig.~\ref{fig:fig4}b can be approximated as
\begin{equation}\label{eq:thick}
\begin{split}
T_2 (\varrho, d) &\approx T_2(\varrho) \left[ 1 + \left(\frac{d_0}{d}\right)^{\beta} \right], \\
d_0 &= d_{0,20} \left(\frac{\varrho}{10^{20}~\text{cm}^{-3}}\right)^{-1/3} \text{,}
\end{split}
\end{equation}
where $T_2(\varrho)$ is the bulk coherence time, $d_{0,20} = 3.5$~nm, and $\beta \approx 2.0$ for the spin-1/2 bath. According to Eq.~(\ref{eq:thick}), the decoherence rate is reduced by more than about 15\% with respect to its bulk value in flakes thinner than $2.5\,d_0 \approx 4\varrho^{-1/3}$, i.e. about four times the average distance between the bath spins, in agreement with the diameter of the effective electron spin bath, $2r_{\text{3D}}$, reported in Ref.~\cite{clua-provost_spin_2026}. This means that the electron-spin-bath-limited coherence time is enhanced in flakes thinner than 9 to 19~nm for densities between $10^{20}$ and $10^{19}$~cm$^{-3}$, which is a much larger thickness range than for the nuclear spin bath.

The different thickness ranges of the nuclear and electron spin baths have an important consequence. In flakes thinner than $2.5\,d_0$ but thicker than a monolayer, the electron-spin-bath contribution is reduced while the nuclear contribution remains unchanged, thus few-nanometer-thick flakes tend to become nuclear-spin limited even when the bulk crystal is limited by paramagnetic defects. For instance, a spin-1/2 bath of $10^{20}$~cm$^{-3}$ limits the coherence below the nuclear limit only in flakes thicker than about 3.5~nm, see Fig.~\ref{fig:fig4}b. This prediction agrees with our recent spin-echo measurements on neutron-irradiated hBN~\cite{clua-provost_spin_2026}.

The same analysis applies to the instantaneous diffusion caused by the $V_{\text{B}}^-$ ensemble, see Fig.~\ref{fig:fig4}c. Since the bath $V_{\text{B}}^-$ centers that are not flipped by the pulses are refocused in the echo, a flipped fraction $f$ of a bath of density $\varrho$ is equivalent to a fully flipped bath of density $f\varrho$, thus $T_{\text{ID}}$ follows Eq.~(\ref{eq:thick}) with $\varrho$ replaced by $f\varrho$, $d_{0,20} = 1.3$~nm, and $\beta \approx 1.7$. Importantly, thinning the flake suppresses the instantaneous diffusion much less than the spin-1/2 Hahn-echo decoherence. Between 15~nm and the bilayer, $T_{\text{ID}}$ increases only by a factor of 6 to 19 for $f = 0.439$. Consequently, instantaneous diffusion is expected to dominate the decoherence in few-layer flakes hosting dense $V_{\text{B}}^-$ ensembles. This is consistent with the recent XY-8 measurements of Lee \textit{et al.}~\cite{lee_infinite-temperature_2026} on neutron-irradiated h$^{10}$B$^{15}$N flakes with 68~ppm $V_{\text{B}}^-$ centers.

\subsection{Stretch exponents and the dimensionality of the spin bath}
The shape of the coherence function carries information on the dimensionality and the dynamics of the spin bath. For a probe spin coupled through the secular dipolar coupling to randomly placed bath spins in $D$ dimensions, the averaging over the bath configurations yields $-\ln\mathcal{L} \propto [J^2 \chi(t)]^{D/2\alpha}$, where $\alpha = 3$ is the exponent of the dipolar coupling and $\chi(t)$ is the phase variance accumulated in the noise of a single bath spin~\cite{davis_probing_2023}. For a fluctuating bath with correlation time $\tau_{\text{c}}$, the Hahn-echo phase variance grows as $t^3$ at early times, $t \ll \tau_{\text{c}}$, and linearly at late times, $t \gg \tau_{\text{c}}$, thus the stretch exponent changes from $3D/2\alpha$ to $D/2\alpha$~\cite{davis_probing_2023}. For quasi-static couplings, such as the static dipolar fields of the bath $V_{\text{B}}^-$ centers responsible for the free-induction decay and the instantaneous diffusion, the phase grows linearly with time and the exponent is $D/\alpha$ at all times. The expected values are summarized in Table~\ref{tab:exponents}.

\begin{table*}[t]
\centering
\caption{Stretch exponent $n$ of the coherence decay for a probe spin coupled to randomly placed dipolar ($\alpha = 3$) bath spins in $D$ dimensions, according to the Gauss-Markov model of Ref.~\cite{davis_probing_2023}, compared with our simulations at $B = 20$~mT for a 15-nm-thick slab (bulk-like) and the bilayer ($d = 0.67$~nm). The early and late slopes were obtained with gCCE-2 at $10^{19}$~cm$^{-3}$, the full-window exponents of the spin-1/2 bath with pCCE(2,5) for all densities.}
\label{tab:exponents}
\begin{ruledtabular}
\begin{tabular}{llcccc}
Process & Regime & 3D & 2D & Bulk-like & Bilayer \\
\hline
Echo, fluctuating bath & early, $3D/2\alpha$ & 3/2 & 1 & 1.41 & -- \\
 & late, $D/2\alpha$ & 1/2 & 1/3 & 0.61 & 0.30 \\
 & full window & -- & -- & 1.00--1.08 & 0.38--0.39 \\
Static couplings (FID, ID) & $D/\alpha$ & 1 & 2/3 & 0.98--0.99 & 0.665--0.673 \\
\end{tabular}
\end{ruledtabular}
\end{table*}

Fig.~\ref{fig:fig4}d demonstrates these two regimes for the spin-1/2 bath in a 15-nm-thick slab, which is close to the bulk limit. On a log-log scale, $-\ln\mathcal{L}$ consists of two straight segments with slopes of 1.41 and 0.61, close to the early and late three-dimensional values of 3/2 and 1/2, which cross at $t \approx 0.83\,T_2$, providing an estimate of the correlation time of the bath noise. A single stretched exponential fitted over the full time window yields $n = 0.90$ (1.00 after the pCCE correction), which is dominated by the late-time exponent, since most of the fitted time window lies beyond the crossover.

As can be seen in Fig.~\ref{fig:fig4}e, the full-window exponent of the spin-1/2 bath decreases from $n \approx 1.0$ at 15~nm to $n \approx 0.39$ in the bilayer, where the late-time slope of 0.30 is close to the two-dimensional value of 1/3, see Table~\ref{tab:exponents}. In contrast, the instantaneous diffusion, which originates from quasi-static couplings, shows a single exponent at all times, which decreases from $n \approx 1$ in bulk to $n \approx 2/3$ in the bilayer, see Fig.~\ref{fig:fig4}f.
Lee \textit{et al.} observed an exponent of $0.69 \pm 0.06$ in a 3-nm-thick flake, compared to $n \approx 1$ in thick flakes, and interpreted it as the $D/3 = 2/3$ exponent of a two-dimensional dipolar ensemble~\cite{lee_infinite-temperature_2026}. According to Table~\ref{tab:exponents}, a fluctuating two-dimensional bath would give $D/2\alpha = 1/3$ under XY-8 decoupling rather than 2/3. The observed exponent is instead consistent with the quasi-static couplings between the driven $V_{\text{B}}^-$ centers, i.e. instantaneous diffusion, for which our simulations give $n \approx 0.70$ to 0.75 for the thickness-to-distance ratio of the 3-nm-thick flake of Ref.~\cite{lee_infinite-temperature_2026}.

\subsection{Simple formulas for estimating the coherence time}
Since the full-window exponents of all electron spin baths are close to one (except very thin samples), the corresponding decoherence rates can be added, see Eq.~(\ref{eq:recsum}). Based on the results above, the Hahn-echo ($N = 1$) or multi-pulse (CPMG or XY-N with $N$ pulses) coherence time limited by the electron spin baths can be estimated as
\begin{equation}\label{eq:master}
\begin{split}
\frac{1}{T_2^{\text{el}}} \approx{}& \frac{F_{\text{e}}(d)}{g(N)} \left[ \frac{\varrho_{\text{spin-1/2}}}{c_{\text{spin-1/2}}} + \frac{\varrho_{\text{spin-1}}}{c_{\text{spin-1}}} \right] \\
&+ F_{\text{ID}}(d) \frac{ f (1+p_0) \varrho_{\text{V}_{\text{B}}}}{c_{\text{ID}}} + F_{\text{e}}(d) \frac{\varrho_{\text{V}_{\text{B}}}}{c_{\text{spin-1}}},
\end{split}
\end{equation}
where $g(N)$ is given by Eq.~(\ref{eq:gN}), $F_{\text{e}}(d) = [1 + (d_0/d)^{\beta}]^{-1}$ and $F_{\text{ID}}(d) = [1 + (d_0^{\text{ID}}/d)^{\beta_{\text{ID}}}]^{-1}$ account for the finite thickness ($F = 1$ in bulk), $f$ is the fraction of the bath $V_{\text{B}}^-$ centers flipped by the pulses, see Eqs.~(\ref{eq:TID}) and (\ref{eq:Pflip}), and the term $\varrho_{\text{V}_{\text{B}}} / c_{\text{spin-1}}$ is an estimate of the decoherence caused by flip-flops in the $V_{\text{B}}^-$ ensemble, for which we assume no suppression by decoupling, i.e.\ no $1/g(N)$ prefactor. The constants are summarized in Table~\ref{tab:formulas}. Similarly, the free-induction (Ramsey) dephasing caused by the $V_{\text{B}}^-$ ensemble is $1/T_{2,\text{V}_{\text{B}}}^* = (1-p_0)\varrho_{\text{V}_{\text{B}}} / c^*$. The total coherence time is then obtained by combining $T_2^{\text{el}}$ with the nuclear contribution through Eq.~(\ref{eq:cohall}), or, when the nuclear decay is also close to exponential, by adding the rates. Eqs.~(\ref{eq:master}) and (\ref{eq:gN}) are valid for magnetic fields away from the level anticrossings and the cross-relaxation resonances of the bath spins.

\begin{table*}[t]
\centering
\caption{Parameters of the simple formulas for estimating the electron-spin-bath-limited coherence time of the $V_{\text{B}}^-$ center. Densities are given in units of $10^{19}$~cm$^{-3}$ ($= 180$~ppm of the boron sites). }
\label{tab:formulas}
\begin{ruledtabular}
\begin{tabular}{lll}
Quantity & Expression or value & Remark \\
\hline
$c_{\text{spin-1/2}}$ & $1.15~\mu$s & Hahn echo, $T_2 = c/\varrho$, $n \approx 1$ \\
$c_{\text{spin-1}}$ & $0.86~\mu$s & Hahn echo, $T_2 = c/\varrho$, $n \approx 1$ \\
$c^*$ & $0.060~\mu$s & $V_{\text{B}}^-$ bath, Ramsey, $T_2^* = c^*/[(1-p_0)\varrho]$ \\
$c_{\text{ID}}$ & $0.24~\mu$s & $V_{\text{B}}^-$ bath, echo and CPMG, $T_{\text{ID}} = c_{\text{ID}}/[f(1+p_0)\varrho]$ \\
$f$ & $0.079$ to $0.439$ & flipped fraction of the $V_{\text{B}}^-$ bath, h$^{10}$B$^{15}$N, $\Omega = 5$ to $50$~MHz \\
$g(N)$ & $1 + 0.31\,(N-1)^{0.94}$ & CPMG or XY-N gain, ideal pulses \\
$d_0$, $\beta$ & $3.5~\text{nm} \times (\varrho/10)^{-1/3}$, $2.0$ & thickness dependence, Eq.~(\ref{eq:thick}), spin-1/2 bath \\
$d_0^{\text{ID}}$, $\beta_{\text{ID}}$ & $1.3~\text{nm} \times (f\varrho/10)^{-1/3}$, $1.7$ & thickness dependence of the instantaneous diffusion \\
\end{tabular}
\end{ruledtabular}
\end{table*}

\section{Discussion}

Our results establish a complete picture of the decoherence of the $V_{\text{B}}^-$ center caused by paramagnetic defects. In all electron spin baths, the coherence time is inversely proportional to the defect density, essentially independent of the magnetic field away from level anticrossings, and the coherence decays nearly exponentially. In the following, we use these findings to discuss experimental observations and to propose experimental tests.

The nuclear spin bath limits the Hahn-echo coherence time of the $V_{\text{B}}^-$ center in bulk hBN to about 0.2~$\mu$s at low magnetic fields~\cite{tarkanyi_understanding_2026,lee_magnetic-field_2026,florez_tuning_2026}. According to Table~\ref{tab:formulas}, electron spin baths reduce the coherence time below this limit when $\varrho_{\text{spin-1/2}} \gtrsim 6 \times 10^{19}$~cm$^{-3}$, $\varrho_{\text{spin-1}} \gtrsim 4 \times 10^{19}$~cm$^{-3}$, or $ \varrho_{\text{V}_{\text{B}}} \gtrsim 2 \times 10^{19}$~cm$^{-3}$ for an unpolarized $V_{\text{B}}^-$ ensemble driven by strong pulses ($f = 0.439$) and $\varrho_{\text{V}_{\text{B}}} \gtrsim 1 \times 10^{20}$~cm$^{-3}$ for weak pulses ($f = 0.079$), considering only the instantaneous diffusion. Including the flip-flops within the $V_{\text{B}}^-$ ensemble, see Eq.~(\ref{eq:master}), lowers these thresholds to about $1.4 \times 10^{19}$ and $3 \times 10^{19}$~cm$^{-3}$, respectively. The shortest reported coherence times of a few tens of nanoseconds~\cite{gottscholl_spin_2021,liu_coherent_2022,haykal_decoherence_2022,murzakhanov_electronnuclear_2022,rizzato_extending_2023,ramsay_coherence_2023,gong_coherent_2023,gong_isotope_2024} would require spin-1/2 defect densities of the order of $10^{20}$~cm$^{-3}$, i.e.\ about 0.2\% of the boron sites, if they were caused by spin-1/2 defects alone, whereas with strong pulses a three times lower $V_{\text{B}}^-$ density is sufficient through instantaneous diffusion. Since such $V_{\text{B}}^-$ densities can be reached by high-fluence neutron irradiation~\cite{li_defect_2021,gong_coherent_2023}, we conclude that in dense $V_{\text{B}}^-$ ensembles the coherence time of the probed centers are most likely limited by the other $V_{\text{B}}^-$ centers rather than by other paramagnetic defects. Conversely, coherence times close to the nuclear limit indicate that the densities are well below these thresholds.

Our results also suggest simple guidelines for choosing the experimental conditions for a given sample. (i) In samples with low defect concentrations, the coherence is limited by the nuclear spins, thus the coherence time can be extended by increasing the magnetic field~\cite{tarkanyi_understanding_2026,lee_magnetic-field_2026}, by dynamical decoupling, or, in monolayers and graphene-single layer hBN-graphene structures, by working at low fields of 10 to 25~mT with the field aligned with the $c$-axis~\cite{florez_tuning_2026}. (ii) In samples dominated by spin-1/2 or other non-resonant paramagnetic impurities, the coherence time is field independent except at fields corresponding to cross-relaxation resonances and the GSLAC, thus, one should avoid the vicinity of 62 and 124~mT for a spin-1/2 bath. In this case, dynamical decoupling and the exfoliation of flakes thinner than about 10 to 20~nm are the most efficient ways to extend the coherence. (iii) In dense $V_{\text{B}}^-$ ensembles, e.g., in neutron-irradiated samples, the coherence is limited by instantaneous diffusion, which is not improved by the magnetic field, dynamical decoupling, or optical polarization. Here, Hamiltonian engineering sequences~\cite{choi_robust_2020,gong_coherent_2023}, weaker and more selective pulses that reduce $f$, or thinner flakes are required to increase the coherence time.

Dynamical decoupling was reported to extend the coherence of $V_{\text{B}}^-$ ensembles in natural hBN from 58.5~ns to 4.2~$\mu$s with $N = 1000$ pulses~\cite{rizzato_extending_2023,florez_tuning_2026}, and continuous driving achieved a comparable extension~\cite{ramsay_coherence_2023}. According to Eq.~(\ref{eq:TID}), the instantaneous diffusion, which is not suppressed by the pulses, sets an upper bound on the density of the $V_{\text{B}}^-$ centers flipped by the pulses in such samples, $ f \varrho_{\text{V}_{\text{B}}} \lesssim 4 \times 10^{17}$~cm$^{-3}$ for an unpolarized ensemble, i.e., $ \varrho_{\text{V}_{\text{B}}} \lesssim$ $1 \times 10^{18}$~cm$^{-3}$ for $f = 0.439$. Paramagnetic defects that are not driven by the pulses are much less constraining, since a spin-1/2 bath of $10^{19}$~cm$^{-3}$ would limit $T_2$ to about 28~$\mu$s at $N=100$ and to more than 200~$\mu$s at $N=1000$. In samples with dense $V_{\text{B}}^-$ ensembles, on the other hand, the interactions between the driven $V_{\text{B}}^-$ centers must be suppressed by Hamiltonian engineering sequences, as demonstrated in Ref.~\cite{gong_coherent_2023}, or by working with selective pulses.

Few-layer hBN flakes hosting $V_{\text{B}}^-$ centers have already been realized~\cite{Durand-2023,clua-provost_impact_2024,clua-provost_spin_2026,lee_infinite-temperature_2026}. Our results predict that the paramagnetic contribution to the decoherence is reduced in flakes thinner than about 9 to 19~nm (for $10^{20}$ to $10^{19}$~cm$^{-3}$) and increases by one to two orders of magnitude in the bilayer, while the nuclear contribution is reduced only in the monolayer~\cite{florez_tuning_2026}. The instantaneous diffusion is reduced less, by a factor of 6 to 19 in the bilayer, thus in few-layer flakes with dense $V_{\text{B}}^-$ ensembles it may dominate the decoherence even more than in bulk. The thickness-induced enhancement of the coherence time observed in high-density samples~\cite{clua-provost_spin_2026,lee_infinite-temperature_2026} is consistent with these predictions, and the stretch exponent close to 2/3 observed in 3-nm-thick flakes~\cite{lee_infinite-temperature_2026} identifies the quasi-static couplings between the driven $V_{\text{B}}^-$ centers as the dominant decoherence mechanism. Measuring the coherence time as a function of the flake thickness from about 20~nm down to a few layers can therefore separate the electron spin and the nuclear spin contributions.

Together with the recent studies of the nuclear spin bath~\cite{tarkanyi_understanding_2026,lee_magnetic-field_2026,florez_tuning_2026}, our results complete the microscopic noise model of the $V_{\text{B}}^-$ center in hBN. Since the nuclear-spin-limited coherence time increases by orders of magnitude with the magnetic field, while the electron-spin-bath-limited coherence time is field independent, paramagnetic defects are expected to become the dominant decoherence source at elevated fields and under dynamical decoupling, even at moderate defect concentrations. Consequently, the benefits of isotope engineering and high magnetic fields can only be fully exploited in samples with a controlled paramagnetic defect content. Furthermore, the nuclear and electron spin noise respond differently to the sample geometry, as the nuclear contribution is reduced only in the monolayer, while the electron spin contribution is reduced over a thickness range of 10 to 20~nm. Therefore, measurements of the coherence time as a function of the magnetic field, the number of pulses, the refocusing pulse angle, and the flake thickness provide a systematic route to disentangle the different noise sources in a given sample. For ensemble sensing, our results imply a trade-off between the number of sensor spins and their coherence time. Since $T_2 \propto 1/\varrho_{\text{V}_{\text{B}}}$ when the $V_{\text{B}}^-$ ensemble limits the coherence, the product of the density and the coherence time saturates, and increasing the $V_{\text{B}}^-$ density beyond this point does not improve the sensitivity.

Finally, we note that the results are not specific to the $V_{\text{B}}^-$ center. The reciprocal density dependence, the universal pulse-number dependence, the two-dimensional thickness scaling, and the instantaneous diffusion formula rely only on the $1/r^3$ dipolar coupling and on the secular approximation. Therefore, they apply to other spin qubits embedded in dilute electron spin baths in other van der Waals materials. For a qubit with a $\Delta m_S = 1$ transition and a bath of $g \approx 2$ spins without resolved hyperfine structure, the prefactors of Table~\ref{tab:formulas} can be used directly, while the positions of the cross-relaxation resonances must be adapted to the ZFS of the qubit.

\section{Methods}

\subsection{Cluster-correlation expansion}
The coherence functions were computed with the conventional cluster-correlation expansion (CCE)~\cite{yang_quantum_2008} and with the generalized CCE (gCCE)~\cite{onizhuk_probing_2021} as implemented in the PyCCE package~\cite{onizhuk_pycce_2021}. The magnetic field and density dependences in the spin-1/2 and spin-1 baths were obtained with gCCE-2, the pulse-number dependence with conventional CCE-2, and the $V_{\text{B}}^-$ bath results with conventional CCE-1. The thickness dependence of the spin-1/2 bath was obtained with gCCE-2 and corrected with the partition-based pCCE(2,5), see below. The central $V_{\text{B}}^-$ spin ($S=1$, $D = 3.48$~GHz) was placed at the origin, and the qubit was defined by the $m_S = 0$ and $m_S = -1$ states. The magnetic field was applied parallel to the $c$-axis. Bath spins were treated as point dipoles with an isotropic gyromagnetic ratio of $\gamma = -17608.6$~kHz/G, i.e.\ $g = 2.0023$, coupled to each other and to the central spin by the magnetic dipole-dipole interaction. The spin-1/2 bath consisted of electron spins with no further interactions. The spin-1 bath consisted of $S=1$ spins with an axial ZFS of $D_{\text{bath}} = 2$~GHz along the $c$-axis, while the $V_{\text{B}}^-$ bath consisted of $S=1$ spins with $D_{\text{bath}} = 3.48$~GHz.

\subsection{Bath configurations and states}
For each density $\varrho$, random bath configurations were generated by placing the bath spins uniformly at random in a $100 \times 100 \times 100$~nm$^3$ box. Only bath spins within the bath radius $r_{\text{bath}}$ of the central spin were included, and pairs of bath spins within the dipolar cut-off radius $r_{\text{dip}}$ were included in the clusters, with $r_{\text{bath}} = r_{\text{dip}} = 6~\text{nm} \times (\varrho/10^{20}~\text{cm}^{-3})^{-1/3}$. This scaling keeps the average number of bath spins within the bath radius constant (about 90). Owing to the scale invariance of the dipolar bath, it also keeps the ratio between the weakest included coupling and the typical coupling at the average inter-spin distance constant. Accordingly, the convergence is controlled by the relative rather than the absolute interaction strength, and the same relative accuracy is achieved at all densities. For the spin-1/2 and spin-1 baths, we used the second-order CCE and averaged the coherence function over 500 random bath configurations and, for each configuration, over 100 randomly sampled pure product states of the bath spins (bath-state sampling)~\cite{seo_quantum_2016,onizhuk_probing_2021,park_decoherence_2022}. The random number generator was seeded independently for each configuration. For the $V_{\text{B}}^-$ bath, we used the first-order CCE with 1000 random bath configurations and a mixed initial bath state, $\hat{\rho}_{\text{bath}} = \text{diag}[(1-p_0)/2, p_0, (1-p_0)/2]$ in the $\{+1, 0, -1\}$ basis for each bath spin, or a fully mixed state for the unpolarized bath. For the free-induction decay, no refocusing pulse was applied. For the instantaneous diffusion, a Hahn-echo $\pi$ pulse was applied to both the central spin and the bath $V_{\text{B}}^-$ centers. Since the default bath pulse of PyCCE rotates the full spin-1 manifold, i.e.\ it swaps $m_S = +1$ and $-1$, we replaced it with a selective rotation that swaps the $m_S = 0$ and $-1$ states of each bath spin and leaves $m_S = +1$ unchanged, as appropriate for a MW pulse resonant with the $|0\rangle \leftrightarrow |-1\rangle$ transition. The qubit states of the central spin were explicitly set to $|0\rangle$ and $|-1\rangle$. This model requires the $|0\rangle \leftrightarrow |\pm 1\rangle$ transitions to be separated by more than the pulse bandwidth, thus it is not valid at the lowest magnetic fields of a few mT. To verify the $1/f$ scaling of Eq.~(\ref{eq:TID}), we repeated the instantaneous diffusion simulations at $B = 20$~mT with the bath pulse applied only to a randomly selected fraction $f$ of the bath $V_{\text{B}}^-$ centers, for Hahn-echo and CPMG sequences. In these simulations, the bath radius was scaled with the density of the flipped spins, $f\varrho$. The resulting instantaneous diffusion times follow $T_{\text{ID}}(\varrho, f) = T_{\text{ID}}(\varrho, f=1)/f$ within 5\%, independently of the number of pulses. Accordingly, the $T_{\text{ID}}$ values shown in Figs.~\ref{fig:fig1}f, \ref{fig:fig2}b, \ref{fig:fig2}d, and \ref{fig:fig2}f were obtained by rescaling the $f = 1$ results by $1/f$.

\subsection{Pulse sequences and fitting}
Hahn-echo and CPMG sequences were simulated with ideal instantaneous $\pi$ pulses about the $x$ axis acting on the central spin only, except for the instantaneous diffusion simulations described above. For each parameter set, the complex coherence functions of the individual configurations were averaged, discarding time points with numerical instabilities ($|\mathcal{L}| > 1$ or undefined values), and the modulus of the average was fitted with $\exp[-(t/T_2)^n]$.

\subsection{Thin slabs}
For the thickness dependence, the bath spins were placed in a slab of thickness $d = n_{\text{L}} \times 0.333$~nm, where $n_{\text{L}}$ is the number of hBN layers, with the central spin in the middle of the slab. Since the reduced decoherence in thin slabs elongates the coherence time, which makes more distant and more weakly coupled bath spins relevant, the in-plane bath and dipolar cut-off radii were increased as $r_{\text{bath}} = \max[R_0, 2.2 R_0 (R_0/d)^{1/2}]$ and $r_{\text{dip}} = \max[R_0, 1.1 R_0 (R_0/d)^{1/2}]$, where $R_0$ is the bulk radius, and the lateral size of the box was set to $\max(100~\text{nm}, 2.2\,r_{\text{bath}})$. This choice follows from the same relative-coupling criterion as in the bulk. In the two-dimensional limit, the average in-plane distance between the bath spins is $(\varrho d)^{-1/2}$ instead of $\varrho^{-1/3}$, and $R_0 (R_0/d)^{1/2} \propto (\varrho d)^{-1/2}$ for $R_0 \propto \varrho^{-1/3}$. Thus, the bath radius scales with the in-plane inter-spin distance, and couplings of the same relative strength are included at all thicknesses. For all slabs, the bath contains about 240 to 330 spins, i.e. more than in the bulk simulations.

\subsection{Partition-based CCE}
In quasi-two-dimensional dipolar baths, strongly coupled clusters of more than two bath spins are frequent, which makes the second-order CCE inaccurate~\cite{schatzle_spin_2024}. We therefore corrected the gCCE-2 thickness series of the spin-1/2 bath with the partition CCE, pCCE(2,$K$), of Ref.~\cite{schatzle_spin_2024}. In this approach, the bath spins of each configuration are grouped into partitions of up to $K$ strongly coupled spins, which are treated exactly, and the cluster expansion is carried out over single partitions and pairs of partitions. Our implementation for the $V_{\text{B}}^-$ center uses the secular approximation, the production geometry, cut-off radii, time grid, and bath seeds, 128 bath configurations, and 20 mean-field bath states per configuration. Clusters of up to 6 spins are treated exactly, and larger clusters are averaged over 10 random pure states. The cluster contributions are averaged over the mean-field states before they are multiplied, which avoids the numerical instabilities ($|\mathcal{L}| > 1$) of the state-wise product at large $K$. For $K = 1$, the implementation reproduces gCCE-2 within 1 to 5\% in $T_2$ and 0.04 in $n$.
For $d \gtrsim 3$~nm, $T_2$ changes by a few percent between $K = 4$ and 5. For one point (2~nm, $10^{20}$~cm$^{-3}$), the $K = 5$ correction was estimated from $K = 4$ using the $K = 4 \to 5$ change at the other densities.

\subsection{Nuclear spin bath}
The nuclear-spin-limited coherence times of Fig.~\ref{fig:fig4}a were obtained in Ref.~\cite{clua-provost_spin_2026} with gCCE up to third order using the methodology of Ref.~\cite{tarkanyi_understanding_2026} for slabs of 1 to 11 layers at $B = 5$, 8, and 10~mT. Since the coherence function exhibits a pronounced ESEEM, the stretched exponential was fitted to its upper envelope.

\subsection{Instantaneous diffusion in thin slabs}
The thickness dependence of the instantaneous diffusion was computed with CCE-1 for $f = 1$ and $p_0 = 1/3$ and 0.9 using $10^4$ bath configurations and 100 logarithmically spaced time points between $10^{-3}$ and 20 times the expected $T_{\text{ID}}$. The bath radius was chosen such that the dipolar phase $J(r_{\text{bath}})\,t_{\text{max}}$ accumulated at the latest time is below 0.05~rad. Time points before 2~ns were excluded from the fits, since they are affected by fast oscillations caused by the non-secular terms. Results for $f < 1$ were obtained exactly from the $f = 1$ results. First, the non-flipped bath spins are refocused in the echo, thus $T_{\text{ID}}(\varrho, f, d) = T_{\text{ID}}(f\varrho, 1, d)$. Second, owing to the scale invariance of the dipolar bath, $T_{\text{ID}} \varrho$ and $n$ depend only on $d\varrho^{1/3}$, which we verified to hold within 1 to 2\% for all densities and thicknesses. For the thinnest flakes at the two lowest densities, the required values of $d (f\varrho)^{1/3}$ lie below the simulated range, and the two-dimensional law $T_{\text{ID}} \propto (f \varrho d)^{-3/2}$ was used.

\section*{Data availability}

The data supporting the findings of this study are available within the paper. The simulation data, the simulation scripts, and the analysis scripts are available at Zenodo, \href{https://doi.org/10.5281/zenodo.25721393}{doi:10.5281/zenodo.25721393}.

\begin{acknowledgments}
We acknowledge the support of the European Union under Horizon Europe for the QRC-4-ESP project (Grant Agreement 101129663) and the QUEST project (Grant Agreement 101156088)
The computations were enabled by resources provided by the National Academic Infrastructure for Supercomputing in Sweden (NAISS) and the Swedish National Infrastructure for Computing (SNIC) at NSC, partially funded by the Swedish Research
Council through grant agreements no. 2022-06725 and no. 2018-05973.
We acknowledge Digital Government Development and Project Management Ltd. for awarding us access to the Komondor HPC facility based in Hungary
\end{acknowledgments}

\section*{Competing interests}

The authors declare no competing interests.

\section*{Author contributions}

Method and model development were carried out by DTP, ATi, ATa, RW, and VI. The numerical studies were performed by DTP, ATa, and VI. All co-authors participated in the discussion of the results. The paper was written by VI with input from all authors. The project was initiated by VI and supervised by VI.

\bibliography{references}

@ARTICLE{Balasubramanian:NatMat2009,
  author = "G. Balasubramanian and P. Neumann and D. Twitchen and M. Markham and R. Kolesov and N. Mizuochi and J. Isoya and J. Achard and J. Beck and J. Tissler and V. Jacques and P. R. Hemmer and F. Jelezko and J. Wrachtrup",
  title = "Ultralong spin coherence time in isotopically engineered diamond",
  journal = "Nat. Mater.",
  volume = "8",
  pages = "383",
  year = "2009",
  url = {http://dx.doi.org/10.1038/nmat2420}
}

@article{DegenRMP2017,
  title = {Quantum sensing},
  author = {Degen, C. L. and Reinhard, F. and Cappellaro, P.},
  journal = {Rev. Mod. Phys.},
  volume = {89},
  issue = {3},
  pages = {035002},
  numpages = {39},
  year = {2017},
  publisher = {American Physical Society},
  doi = {10.1103/RevModPhys.89.035002}
}

@article{DohertyNVreview,
  title = "The nitrogen-vacancy colour centre in diamond",
  journal = "Physics Reports",
  volume = "528",
  number = "1",
  pages = "1 - 45",
  year = "2013",
  doi = "https://doi.org/10.1016/j.physrep.2013.02.001",
  author = "Marcus W. Doherty and Neil B. Manson and Paul Delaney and Fedor Jelezko and J{\"o}rg Wrachtrup and Lloyd C.L. Hollenberg"
}

@article{Durand-2023,
  title = {Optically Active Spin Defects in Few-Layer Thick Hexagonal Boron Nitride},
  author = {Durand, A. and Clua-Provost, T. and Fabre, F. and Kumar, P. and Li, J. and Edgar, J. H. and Udvarhelyi, P. and Gali, A. and Marie, X. and Robert, C. and G\'erard, J. M. and Gil, B. and Cassabois, G. and Jacques, V.},
  journal = {Phys. Rev. Lett.},
  volume = {131},
  issue = {11},
  pages = {116902},
  numpages = {6},
  year = {2023},
  publisher = {American Physical Society},
  doi = {10.1103/PhysRevLett.131.116902}
}

@article{Gruber:Science1997,
  author = {Gruber, A. and Drabenstedt, A. and Tietz, C. and Fleury, L. and Wrachtrup, J. and Borczyskowski, C.
von},
  title = {{Scanning Confocal Optical Microscopy and Magnetic Resonance on Single Defect Centers}},
  journal = {Science},
  volume = {276},
  number = {5321},
  pages = {2012-2014},
  doi = {10.1126/science.276.5321.2012},
  year = {1997}
}

@article{Jelezko:PRL200492,
  author = {Jelezko, F. and Gaebel, T. and Popa, I. and Gruber, A. and Wrachtrup, J.},
  id = {10.1103/PhysRevLett.92.076401},
  j1 = {PRL},
  journal = {Physical Review Letters},
  journal1 = {Phys. Rev. Lett.},
  m1 = {Copyright (C) 2008 The American Physical Society; Please report any problems to prola{\char64}aps.org},
  pages = {076401},
  number = {7},
  publisher = {American Physical Society},
  sp = {076401},
  title = {Observation of Coherent Oscillations in a Single Electron Spin},
  ty = {JOUR},
  url = {http://link.aps.org/abstract/PRL/v92/e076401},
  volume = {92},
  year = {2004}
}

@article{Schirhagl2014,
  author = {Schirhagl, Romana and Chang, Kevin and Loretz, Michael and Degen, Christian L.},
  title = {Nitrogen-Vacancy Centers in Diamond: Nanoscale Sensors for Physics and Biology},
  journal = {Annual Review of Physical Chemistry},
  volume = {65},
  number = {1},
  pages = {83-105},
  year = {2014},
  doi = {10.1146/annurev-physchem-040513-103659}
}

@article{Tetienne2014,
  author = {Tetienne, J.-P. and Hingant, T. and Kim, J.-V. and others},
  title = {Nanoscale imaging and control of domain-wall hopping with a nitrogen-vacancy center microscope},
  journal = {Science},
  volume = {344},
  pages = {1366--1369},
  year = {2014},
  doi = {10.1126/science.1250113}
}

@article{Thiel2016,
  author = {Thiel, L. and Rohner, D. and Ganzhorn, M. and others},
  title = {Quantitative nanoscale vortex imaging using a nitrogen-vacancy spin sensor},
  journal = {Nature Nanotechnology},
  volume = {11},
  pages = {677--681},
  year = {2016},
  doi = {10.1038/nnano.2016.63}
}

@article{Udvarhelyi-2023,
  title = {A planar defect spin sensor in a two-dimensional material susceptible to strain and electric fields},
  volume = {9},
  doi = {10.1038/s41524-023-01111-7},
  number = {1},
  journal = {npj Computational Materials},
  publisher = {Springer Science and Business Media LLC},
  author = {Udvarhelyi,  P{\'e}ter and Clua-Provost,  Tristan and Durand,  Alrik and Li,  Jiahan and Edgar,  James H. and Gil,  Bernard and Cassabois,  Guillaume and Jacques,  Vincent and Gali,  Adam},
  year = {2023}
}

@article{babar_low-symmetry_2024,
  title = {Low-symmetry vacancy-related spin qubit in hexagonal boron nitride},
  volume = {10},
  doi = {10.1038/s41524-024-01361-z},
  pages = {184},
  number = {1},
  journal = {npj Computational Materials},
  publisher = {Nature Publishing Group},
  author = {Babar, Rohit and Barcza, Gergely and Pershin, Anton and Park, Hyoju and Bulancea Lindvall, Oscar and Thiering, Gerg{\H{o}} and Legeza, {\"O}rs and Warner, Jamie H. and Abrikosov, Igor A. and Gali, Adam and Iv{\'a}dy, Viktor},
  year = {2024}
}

@article{baber_excited_2022,
  title = {Excited State Spectroscopy of Boron Vacancy Defects in Hexagonal Boron Nitride Using Time-Resolved Optically Detected Magnetic Resonance},
  volume = {22},
  doi = {10.1021/acs.nanolett.1c04366},
  pages = {461--467},
  number = {1},
  journal = {Nano Letters},
  author = {Baber, Simon and Malein, Ralph Nicholas Edward and Khatri, Prince and Keatley, Paul Steven and Guo, Shi and Withers, Freddie and Ramsay, Andrew J. and Luxmoore, Isaac J.},
  year = {2022}
}

@article{bar-gill_solid-state_2013,
  title = {Solid-state electronic spin coherence time approaching one second},
  volume = {4},
  doi = {10.1038/ncomms2771},
  number = {1},
  journal = {Nature Communications},
  author = {Bar-Gill, N. and Pham, L. M. and Jarmola, A. and Budker, D. and Walsworth, R. L.},
  year = {2013},
  pages = {1743}
}

@article{bauch_decoherence_2020,
  author = {Bauch, Erik and Singh, Swati and Lee, Junghyun and Hart, Connor A. and Schloss, Jennifer M. and Turner, Matthew J. and Barry, John F. and Pham, Linh M. and Bar-Gill, Nir and Yelin, Susanne F. and Walsworth, Ronald L.},
  title = {Decoherence of ensembles of nitrogen-vacancy centers in diamond},
  journal = {Physical Review B},
  volume = {102},
  pages = {134210},
  year = {2020},
  doi = {10.1103/PhysRevB.102.134210}
}

@article{benedek_symmetric_2023,
  title = {Symmetric carbon tetramers forming spin qubits in hexagonal boron nitride},
  volume = {9},
  doi = {10.1038/s41524-023-01135-z},
  pages = {1--10},
  number = {1},
  journal = {npj Computational Materials},
  publisher = {Nature Publishing Group},
  author = {Benedek, Zsolt and Babar, Rohit and Ganyecz, {\'A}d{\'a}m and Szilv{\'a}si, Tibor and Legeza, {\"O}rs and Barcza, Gergely and Iv{\'a}dy, Viktor},
  year = {2023}
}

@misc{biswas_quantum_2025,
  title = {Quantum sensing with a spin ensemble in a two-dimensional material},
  doi = {10.48550/arXiv.2509.08984},
  number = {{arXiv}:2509.08984},
  publisher = {{arXiv}},
  author = {Biswas, Souvik and Scuri, Giovanni and Huffman, Noah and Rosenthal, Eric I. and Gong, Ruotian and Poirier, Thomas and Gao, Xingyu and Vaidya, Sumukh and Stein, Abigail J. and Weissman, Tsachy and Edgar, James H. and Li, Tongcang and Zu, Chong and Vu{\v{c}}kovi{\'c}, Jelena and Choi, Joonhee},
  year = {2025},
  eprint = {2509.08984 [quant-ph]}
}

@article{cambria_scalable_2025,
  title = {Scalable Parallel Measurement of Individual Nitrogen-Vacancy Centers},
  volume = {15},
  doi = {10.1103/jdzq-jbfz},
  pages = {031015},
  number = {3},
  journal = {Physical Review X},
  publisher = {American Physical Society},
  author = {Cambria, Matthew and Chand, Saroj and Reiter, Caitlin Mary and Kolkowitz, Shimon},
  year = {2025}
}

@article{carr_effects_1954,
  author = {Carr, H. Y. and Purcell, E. M.},
  title = {Effects of Diffusion on Free Precession in Nuclear Magnetic Resonance Experiments},
  journal = {Physical Review},
  volume = {94},
  pages = {630},
  year = {1954},
  doi = {10.1103/PhysRev.94.630}
}

@article{chejanovsky_single-spin_2021,
  title = {Single-spin resonance in a van der Waals embedded paramagnetic defect},
  volume = {20},
  doi = {10.1038/s41563-021-00979-4},
  pages = {1079--1084},
  number = {8},
  journal = {Nature Materials},
  author = {Chejanovsky, Nathan and Mukherjee, Amlan and Geng, Jianpei and Chen, Yu-Chen and Kim, Youngwook and Denisenko, Andrej and Finkler, Amit and Taniguchi, Takashi and Watanabe, Kenji and Dasari, Durga Bhaktavatsala Rao and Auburger, Philipp and Gali, Adam and Smet, Jurgen H. and Wrachtrup, J{\"o}rg},
  year = {2021}
}

@article{choi_robust_2020,
  author = {Choi, Joonhee and Zhou, Hengyun and Knowles, Helena S. and Landig, Renate and Choi, Soonwon and Lukin, Mikhail D.},
  title = {Robust Dynamic Hamiltonian Engineering of Many-Body Spin Systems},
  journal = {Physical Review X},
  volume = {10},
  pages = {031002},
  year = {2020},
  doi = {10.1103/PhysRevX.10.031002}
}

@article{clua-provost_impact_2024,
  title = {Impact of Thickness-Dependent Nanophotonic Effects on the Optical Response of Color Centers in Hexagonal Boron Nitride},
  volume = {24},
  doi = {10.1021/acs.nanolett.4c03300},
  pages = {12915--12920},
  number = {41},
  journal = {Nano Letters},
  publisher = {American Chemical Society},
  author = {Clua-Provost, Tristan and Durand, Alrik and Frauni{\'e}, Jules and Robert, C{\'e}dric and Marie, Xavier and Li, Jiahan and Edgar, James H. and Gil, Bernard and G{\'e}rard, Jean-Michel and Cassabois, Guillaume and Jacques, Vincent},
  year = {2024}
}

@article{clua-provost_spin-dependent_2024,
  title = {Spin-dependent photodynamics of boron-vacancy centers in hexagonal boron nitride},
  volume = {110},
  doi = {10.1103/PhysRevB.110.014104},
  pages = {014104},
  number = {1},
  journal = {Physical Review B},
  author = {Clua-Provost, T. and Mu, Z. and Durand, A. and Schrader, C. and Happacher, J. and Bocquel, J. and Maletinsky, P. and Frauni{\'e}, J. and Marie, X. and Robert, C. and Seine, G. and Janzen, E. and Edgar, J. H. and Gil, B. and Cassabois, G. and Jacques, V.},
  year = {2024}
}

@article{clua-provost_spin_2026,
  author = {Clua-Provost, Tristan and Lacaze, J. and Frauni\'{e}, Jules and Mu, Z. and Pozs\'{a}r, D\'{a}niel Tibor and T\'{a}rk\'{a}nyi, Andr\'{a}s and Iv\'{a}dy, Viktor and Poirier, Thomas and Edgar, James H. and Gil, Bernard and Cassabois, Guillaume and Robert, C\'{e}dric and Jacques, Vincent},
  title = {Spin coherence of boron-vacancy centers in atomically-thin hexagonal boron nitride},
  journal = {arXiv:2612.20563},
  year = {2026}
}

@misc{daly_prospects_2025,
  title = {Prospects for Ultralow-Mass Nuclear Magnetic Resonance using Spin Defects in Hexagonal Boron Nitride},
  doi = {10.48550/arXiv.2505.00383},
  number = {{arXiv}:2505.00383},
  publisher = {{arXiv}},
  author = {Daly, Declan M. and Reed, Niko R. and {DeVience}, Stephen J. and Yin, Zechuan and Cremer, Johannes and Beling, Andrew J. and Blanchard, John W. and Walsworth, Ronald L.},
  year = {2025},
  eprint = {2505.00383 [quant-ph]}
}

@article{davis_probing_2023,
  author = {Davis, Emily J. and Ye, Bingtian and Machado, Francisco and Meynell, Simon A. and Wu, Weijie and Mittiga, Thomas and Schenken, William and Joos, Maxime and Kobrin, Bryce and Lyu, Yuanqi and Wang, Zilin and Bluvstein, Dolev and Choi, Soonwon and Zu, Chong and Bleszynski Jayich, Ania C. and Yao, Norman Y.},
  title = {Probing many-body dynamics in a two-dimensional dipolar spin ensemble},
  journal = {Nature Physics},
  volume = {19},
  pages = {836},
  year = {2023},
  doi = {10.1038/s41567-023-01944-5}
}

@article{delange_universal_2010,
  author = {de Lange, G. and Wang, Z. H. and Rist\`e, D. and Dobrovitski, V. V. and Hanson, R.},
  title = {Universal Dynamical Decoupling of a Single Solid-State Spin from a Spin Bath},
  journal = {Science},
  volume = {330},
  pages = {60},
  year = {2010},
  doi = {10.1126/science.1192739}
}

@article{florez_tuning_2026,
  author = {Fl\'orez, Juan M. and Su\'arez Morell, Eric},
  title = {Tuning Boron-Vacancy Qubit Coherence through Layer Number in {hBN}},
  journal = {arXiv:2609.01812},
  year = {2026}
}

@article{fraunie_charge_2025,
  title = {Charge State Tuning of Spin Defects in Hexagonal Boron Nitride},
  volume = {25},
  doi = {10.1021/acs.nanolett.5c00654},
  pages = {5836--5842},
  number = {14},
  journal = {Nano Letters},
  publisher = {American Chemical Society},
  author = {Frauni{\'e}, J. and Clua-Provost, T. and Roux, S. and Mu, Z. and Delpoux, A. and Seine, G. and Lagarde, D. and Watanabe, K. and Taniguchi, T. and Marie, X. and Poirier, T. and Edgar, J. H. and Grisolia, J. and Lassagne, B. and Claverie, A. and Jacques, V. and Robert, C.},
  year = {2025}
}

@article{gao_single_2025,
  title = {Single nuclear spin detection and control in a van der Waals material},
  volume = {643},
  doi = {10.1038/s41586-025-09258-7},
  pages = {943--949},
  number = {8073},
  journal = {Nature},
  author = {Gao, Xingyu and Vaidya, Sumukh and Li, Kejun and Ge, Zhun and Dikshit, Saakshi and Zhang, Shimin and Ju, Peng and Shen, Kunhong and Jin, Yuanbin and Ping, Yuan and Li, Tongcang},
  year = {2025}
}

@article{gong_coherent_2023,
  title = {Coherent dynamics of strongly interacting electronic spin defects in hexagonal boron nitride},
  volume = {14},
  doi = {10.1038/s41467-023-39115-y},
  pages = {3299},
  number = {1},
  journal = {Nature Communications},
  publisher = {Nature Publishing Group},
  author = {Gong, Ruotian and He, Guanghui and Gao, Xingyu and Ju, Peng and Liu, Zhongyuan and Ye, Bingtian and Henriksen, Erik A. and Li, Tongcang and Zu, Chong},
  year = {2023}
}

@article{gong_isotope_2024,
  title = {Isotope engineering for spin defects in van der Waals materials},
  volume = {15},
  doi = {10.1038/s41467-023-44494-3},
  pages = {104},
  number = {1},
  journal = {Nature Communications},
  publisher = {Nature Publishing Group},
  author = {Gong, Ruotian and Du, Xinyi and Janzen, Eli and Liu, Vincent and Liu, Zhongyuan and He, Guanghui and Ye, Bingtian and Li, Tongcang and Yao, Norman Y. and Edgar, James H. and Henriksen, Erik A. and Zu, Chong},
  year = {2024}
}

@article{gottscholl_initialization_2020,
  title = {Initialization and read-out of intrinsic spin defects in a van der Waals crystal at room temperature},
  doi = {10.1038/s41563-020-0619-6},
  pages = {1--6},
  journal = {Nature Materials},
  author = {Gottscholl, Andreas and Kianinia, Mehran and Soltamov, Victor and Orlinskii, Sergei and Mamin, Georgy and Bradac, Carlo and Kasper, Christian and Krambrock, Klaus and Sperlich, Andreas and Toth, Milos and Aharonovich, Igor and Dyakonov, Vladimir},
  year = {2020}
}

@article{gottscholl_spin_2021,
  title = {Spin defects in {hBN} as promising temperature, pressure and magnetic field quantum sensors},
  volume = {12},
  doi = {10.1038/s41467-021-24725-1},
  pages = {4480},
  number = {1},
  journal = {Nature Communications},
  author = {Gottscholl, Andreas and Diez, Matthias and Soltamov, Victor and Kasper, Christian and Krau{\ss}e, Dominik and Sperlich, Andreas and Kianinia, Mehran and Bradac, Carlo and Aharonovich, Igor and Dyakonov, Vladimir},
  year = {2021}
}

@article{gullion_new_1990,
  author = {Gullion, Terry and Baker, David B. and Conradi, Mark S.},
  title = {New, compensated {Carr-Purcell} sequences},
  journal = {Journal of Magnetic Resonance},
  volume = {89},
  pages = {479},
  year = {1990},
  doi = {10.1016/0022-2364(90)90331-3}
}

@article{haykal_decoherence_2022,
  title = {Decoherence of ${\rm V_B^-}$ spin defects in monoisotopic hexagonal boron nitride},
  volume = {13},
  doi = {10.1038/s41467-022-31743-0},
  pages = {4347},
  number = {1},
  journal = {Nature Communications},
  author = {Haykal, A. and Tanos, R. and Minotto, N. and Durand, A. and Fabre, F. and Li, J. and Edgar, J. H. and Iv{\'a}dy, V. and Gali, A. and Michel, T. and Dr{\'e}au, A. and Gil, B. and Cassabois, G. and Jacques, V.},
  year = {2022}
}

@article{he_probing_2025,
  title = {Probing stress and magnetism at high pressures with two-dimensional quantum sensors},
  volume = {16},
  doi = {10.1038/s41467-025-63535-7},
  pages = {8162},
  number = {1},
  journal = {Nature Communications},
  publisher = {Nature Publishing Group},
  author = {He, Guanghui and Gong, Ruotian and Wang, Zhipan and Liu, Zhongyuan and Hong, Jeonghoon and Zhang, Tongxie and Riofrio, Ariana L. and Rehfuss, Zackary and Chen, Mingfeng and Yao, Changyu and Poirier, Thomas and Ye, Bingtian and Wang, Xi and Ran, Sheng and Edgar, James H. and Zhang, Shixiong and Yao, Norman Y. and Zu, Chong},
  year = {2025}
}

@article{healey_quantum_2022,
  title = {Quantum microscopy with van der Waals heterostructures},
  doi = {10.1038/s41567-022-01815-5},
  pages = {1--5},
  journal = {Nature Physics},
  author = {Healey, A. J. and Scholten, S. C. and Yang, T. and Scott, J. A. and Abrahams, G. J. and Robertson, I. O. and Hou, X. F. and Guo, Y. F. and Rahman, S. and Lu, Y. and Kianinia, M. and Aharonovich, I. and Tetienne, J.-P.},
  year = {2022}
}

@article{huang_wide_2022,
  title = {Wide field imaging of van der Waals ferromagnet Fe3GeTe2 by spin defects in hexagonal boron nitride},
  volume = {13},
  doi = {10.1038/s41467-022-33016-2},
  pages = {5369},
  number = {1},
  journal = {Nature Communications},
  publisher = {Nature Publishing Group},
  author = {Huang, Mengqi and Zhou, Jingcheng and Chen, Di and Lu, Hanyi and {McLaughlin}, Nathan J. and Li, Senlei and Alghamdi, Mohammed and Djugba, Dziga and Shi, Jing and Wang, Hailong and Du, Chunhui Rita},
  year = {2022}
}

@article{ivady_ab_2020,
  title = {Ab initio theory of the negatively charged boron vacancy qubit in hexagonal boron nitride},
  volume = {6},
  doi = {10.1038/s41524-020-0305-x},
  pages = {1--6},
  number = {1},
  journal = {npj Computational Materials},
  author = {Iv\'ady, Viktor and Barcza, Gergely and Thiering, Gerg{\H{o}} and Li, Song and Hamdi, Hanen and Chou, Jyh-Pin and Legeza, {"O}rs and Gali, Adam},
  year = {2020}
}

@misc{jules_non-radiative_2025,
  title = {Non-radiative energy transfer between boron vacancies in hexagonal boron nitride and other 2D materials},
  doi = {10.48550/arXiv.2512.03970},
  number = {{arXiv}:2512.03970},
  publisher = {{arXiv}},
  author = {Jules, Frauni{\'e} and Glazov, Mikhail M. and Roux, S{\'e}bastien and Torres-Dias, Abraao Cefas and Crunteanu-Stanescu, Cora and Fournier, Tom and Dehaghani, Maryam S. and Clua-Provost, Tristan and Lagarde, Delphine and Lombez, Laurent and Marie, Xavier and Lassagne, Benjamin and Poirier, Thomas and Edgar, James H. and Jacques, Vincent and Robert, Cedric},
  eprint = {2512.03970 [cond-mat.mtrl-sci]},
  year = {2025}
}

@article{kasper_influence_2020,
  title = {Influence of {Irradiation} on {Defect} {Spin} {Coherence} in {Silicon} {Carbide}},
  volume = {13},
  doi = {10.1103/PhysRevApplied.13.044054},
  number = {4},
  journal = {Physical Review Applied},
  author = {Kasper, C. and Klenkert, D. and Shang, Z. and Simin, D. and Gottscholl, A. and Sperlich, A. and Kraus, H. and Schneider, C. and Zhou, S. and Trupke, M. and Kada, W. and Ohshima, T. and Dyakonov, V. and Astakhov, G. V.},
  year = {2020},
  pages = {044054}
}

@article{kim_decoherence_2015,
  title = {Decoherence of Near-Surface Nitrogen-Vacancy Centers Due to Electric Field Noise},
  volume = {115},
  doi = {10.1103/PhysRevLett.115.087602},
  pages = {087602},
  number = {8},
  journal = {Physical Review Letters},
  publisher = {American Physical Society},
  author = {Kim, M. and Mamin, H.J. and Sherwood, M.H. and Ohno, K. and Awschalom, D.D. and Rugar, D.},
  year = {2015}
}

@article{klauder_spectral_1962,
  author = {Klauder, J. R. and Anderson, P. W.},
  title = {Spectral Diffusion Decay in Spin Resonance Experiments},
  journal = {Physical Review},
  volume = {125},
  pages = {912},
  year = {1962},
  doi = {10.1103/PhysRev.125.912}
}

@article{kumar_magnetic_2022,
  title = {Magnetic Imaging with Spin Defects in Hexagonal Boron Nitride},
  volume = {18},
  doi = {10.1103/PhysRevApplied.18.L061002},
  pages = {L061002},
  number = {6},
  journal = {Physical Review Applied},
  author = {Kumar, P. and Fabre, F. and Durand, A. and Clua-Provost, T. and Li, J. and Edgar, J.H. and Rougemaille, N. and Coraux, J. and Marie, X. and Renucci, P. and Robert, C. and Robert-Philip, I. and Gil, B. and Cassabois, G. and Finco, A. and Jacques, V.},
  year = {2022}
}

@article{lee_infinite-temperature_2026,
  author = {Lee, Wonjae and Zhang, Zhelun and Hall\'{e}n, Jonathan N. and Kim, Sangha and Liu, Vincent S. and Gong, Ruotian and Poirier, Thomas and Ye, Bingtian and Zu, Chong and Edgar, James H. and Laumann, Chris R. and Yao, Norman Y.},
  title = {Infinite-Temperature Spin Transport in a Strongly-Interacting Two-Dimensional Ensemble of Color Centers in Hexagonal Boron Nitride},
  journal = {arXiv:2612.02567},
  year = {2026}
}

@article{lee_magnetic-field_2026,
  title = {Magnetic-Field Dependent {V$_{\rm B}^-$} Spin Decoherence in Hexagonal Boron Nitrides: A First-Principles Study},
  volume = {36},
  doi = {10.1002/adfm.202511274},
  pages = {e11274},
  number = {9},
  journal = {Advanced Functional Materials},
  author = {Lee, Jaewook and Kim, Hyeonsu and Park, Huijin and Seo, Hosung},
  year = {2026}
}

@article{li_defect_2021,
  author = {Li, Jiahan and Glaser, Evan R. and Elias, Christine and Ye, Gaihua and Evans, Dylan and Xue, Lianjie and Liu, Song and Cassabois, Guillaume and Gil, Bernard and Valvin, Pierre and Pelini, Thomas and Yeats, Andrew L. and He, Rui and Liu, Bin and Edgar, James H.},
  title = {Defect Engineering of Monoisotopic Hexagonal Boron Nitride Crystals via Neutron Transmutation Doping},
  journal = {Chemistry of Materials},
  volume = {33},
  pages = {9231},
  year = {2021},
  doi = {10.1021/acs.chemmater.1c02849}
}

@article{liu_coherent_2022,
  title = {Coherent dynamics of multi-spin ${\rm V_B^-}$ center in hexagonal boron nitride},
  volume = {13},
  doi = {10.1038/s41467-022-33399-2},
  pages = {5713},
  number = {1},
  journal = {Nature Communications},
  author = {Liu, Wei and Iv{\'a}dy, Viktor and Li, Zhi-Peng and Yang, Yuan-Ze and Yu, Shang and Meng, Yu and Wang, Zhao-An and Guo, Nai-Jie and Yan, Fei-Fei and Li, Qiang and Wang, Jun-Feng and Xu, Jin-Shi and Liu, Xiao and Zhou, Zong-Quan and Dong, Yang and Chen, Xiang-Dong and Sun, Fang-Wen and Wang, Yi-Tao and Tang, Jian-Shun and Gali, Adam and Li, Chuan-Feng and Guo, Guang-Can},
  year = {2022}
}

@article{lovchinsky_nuclear_2016,
  title = {Nuclear magnetic resonance detection and spectroscopy of single proteins using quantum logic},
  volume = {351},
  doi = {10.1126/science.aad8022},
  pages = {836--841},
  number = {6275},
  journal = {Science},
  publisher = {American Association for the Advancement of Science},
  author = {Lovchinsky, I. and Sushkov, A. O. and Urbach, E. and de Leon, N. P. and Choi, S. and De Greve, K. and Evans, R. and Gertner, R. and Bersin, E. and M{\"u}ller, C. and {McGuinness}, L. and Jelezko, F. and Walsworth, R. L. and Park, H. and Lukin, M. D.},
  year = {2016}
}

@article{lu_dynamical_2026,
  title = {Dynamical freezing for magnetometry in an interacting spin ensemble},
  volume = {653},
  doi = {10.1038/s41586-026-10585-6},
  pages = {1027--1032},
  number = {8116},
  journal = {Nature},
  publisher = {Nature Publishing Group},
  author = {Lu, Ya-Nan and Yuan, Dong and Ma, Yixuan and Liu, Yan-Qing and Jiang, Si and Meng, Xiang-Qian and Xu, Yi-Jie and Chang, Xiu-Ying and Zu, Chong and Zhao, Hong-Zheng and Deng, Dong-Ling and Duan, Lu-Ming and Hou, Pan-Yu},
  year = {2026}
}

@article{march_long_2023,
  title = {Long spin coherence and relaxation times in nanodiamonds milled from polycrystalline $^{12}${C} diamond},
  volume = {20},
  doi = {10.1103/PhysRevApplied.20.044045},
  number = {4},
  journal = {Physical Review Applied},
  author = {March, James E.},
  year = {2023}
}

@article{marek_thermodynamics_2022,
  title = {Thermodynamics of carbon point defects in hexagonal boron nitride},
  author = {Maciaszek, Marek and Razinkovas, Lukas and Alkauskas, Audrius},
  journal = {Phys. Rev. Materials},
  volume = {6},
  issue = {1},
  pages = {014005},
  numpages = {13},
  year = {2022},
  publisher = {American Physical Society},
  doi = {10.1103/PhysRevMaterials.6.014005}
}

@article{meiboom_modified_1958,
  author = {Meiboom, S. and Gill, D.},
  title = {Modified Spin-Echo Method for Measuring Nuclear Relaxation Times},
  journal = {Review of Scientific Instruments},
  volume = {29},
  pages = {688},
  year = {1958},
  doi = {10.1063/1.1716296}
}

@article{murzakhanov_electronnuclear_2022,
  title = {Electron--Nuclear Coherent Coupling and Nuclear Spin Readout through Optically Polarized {VB}-- Spin States in {hBN}},
  volume = {22},
  doi = {10.1021/acs.nanolett.1c04610},
  pages = {2718--2724},
  number = {7},
  journal = {Nano Letters},
  author = {Murzakhanov, Fadis F. and Mamin, Georgy Vladimirovich and Orlinskii, Sergei Borisovich and Gerstmann, Uwe and Schmidt, Wolf Gero and Biktagirov, Timur and Aharonovich, Igor and Gottscholl, Andreas and Sperlich, Andreas and Dyakonov, Vladimir and Soltamov, Victor A.},
  year = {2022}
}

@article{myers_probing_2014,
  title = {Probing Surface Noise with Depth-Calibrated Spins in Diamond},
  volume = {113},
  doi = {10.1103/PhysRevLett.113.027602},
  pages = {027602},
  number = {2},
  journal = {Physical Review Letters},
  publisher = {American Physical Society},
  author = {Myers, B. A. and Das, A. and Dartiailh, M. C. and Ohno, K. and Awschalom, D. D. and Bleszynski Jayich, A. C.},
  year = {2014}
}

@article{onizhuk_probing_2021,
  title = {Probing the {Coherence} of {Solid}-{State} {Qubits} at {Avoided} {Crossings}},
  volume = {2},
  doi = {10.1103/PRXQuantum.2.010311},
  number = {1},
  journal = {PRX Quantum},
  author = {Onizhuk, Mykyta and Miao, Kevin C. and Blanton, Joseph P. and Ma, He and Anderson, Christopher P. and Bourassa, Alexandre and Awschalom, David D. and Galli, Giulia},
  year = {2021},
  pages = {010311}
}

@article{onizhuk_pycce_2021,
  author = {Onizhuk, Mykyta and Galli, Giulia},
  title = {{PyCCE}: A Python Package for Cluster Correlation Expansion Simulations of Spin Qubit Dynamics},
  journal = {Advanced Theory and Simulations},
  volume = {4},
  pages = {2100254},
  year = {2021},
  doi = {10.1002/adts.202100254}
}

@article{park_decoherence_2022,
  author = {Park, Huijin and Lee, Junghyun and Han, Sangwon and Oh, Sangwon and Seo, Hosung},
  title = {Decoherence of nitrogen-vacancy spin ensembles in a nitrogen electron-nuclear spin bath in diamond},
  journal = {npj Computational Materials},
  volume = {8},
  pages = {95},
  year = {2022},
  doi = {10.1038/s41524-022-00778-8}
}

@article{ramsay_coherence_2023,
  title = {Coherence protection of spin qubits in hexagonal boron nitride},
  volume = {14},
  doi = {10.1038/s41467-023-36196-7},
  pages = {461},
  number = {1},
  journal = {Nature Communications},
  publisher = {Nature Publishing Group},
  author = {Ramsay, Andrew J. and Hekmati, Reza and Patrickson, Charlie J. and Baber, Simon and Arvidsson-Shukur, David R. M. and Bennett, Anthony J. and Luxmoore, Isaac J.},
  year = {2023}
}

@article{rizzato_extending_2023,
  title = {Extending the coherence of spin defects in {hBN} enables advanced qubit control and quantum sensing},
  volume = {14},
  doi = {10.1038/s41467-023-40473-w},
  pages = {5089},
  number = {1},
  journal = {Nature Communications},
  publisher = {Nature Publishing Group},
  author = {Rizzato, Roberto and Schalk, Martin and Mohr, Stephan and Hermann, Jens C. and Leibold, Joachim P. and Bruckmaier, Fleming and Salvitti, Giovanna and Qian, Chenjiang and Ji, Peirui and Astakhov, Georgy V. and Kentsch, Ulrich and Helm, Manfred and Stier, Andreas V. and Finley, Jonathan J. and Bucher, Dominik B.},
  year = {2023}
}

@article{robertson_charge_2025,
  title = {A charge transfer mechanism for optically addressable solid-state spin pairs},
  volume = {21},
  doi = {10.1038/s41567-025-03091-5},
  pages = {1981--1987},
  number = {12},
  journal = {Nature Physics},
  publisher = {Nature Publishing Group},
  author = {Robertson, Islay O. and Whitefield, Benjamin and Scholten, Sam C. and Singh, Priya and Healey, Alexander J. and Reineck, Philipp and Kianinia, Mehran and Barcza, Gergely and Iv{\'a}dy, Viktor and Broadway, David A. and Aharonovich, Igor and Tetienne, Jean-Philippe},
  year = {2025}
}

@article{romach_spectroscopy_2015,
  title = {Spectroscopy of Surface-Induced Noise Using Shallow Spins in Diamond},
  volume = {114},
  doi = {10.1103/PhysRevLett.114.017601},
  pages = {017601},
  number = {1},
  journal = {Physical Review Letters},
  publisher = {American Physical Society},
  author = {Romach, Y. and M{\"u}ller, C. and Unden, T. and Rogers, L.J. and Isoda, T. and Itoh, K.M. and Markham, M. and Stacey, A. and Meijer, J. and Pezzagna, S. and Naydenov, B. and {McGuinness}, L.P. and Bar-Gill, N. and Jelezko, F.},
  year = {2015}
}

@article{rondin_magnetometry_2014,
  title = {Magnetometry with nitrogen-vacancy defects in diamond},
  volume = {77},
  doi = {10.1088/0034-4885/77/5/056503},
  pages = {056503},
  number = {5},
  journal = {Reports on Progress in Physics},
  publisher = {{IOP} Publishing},
  author = {Rondin, L and Tetienne, J-P and Hingant, T and Roch, J-F and Maletinsky, P and Jacques, V},
  year = {2014}
}

@article{rovny_nanoscale_2022,
  title = {Nanoscale covariance magnetometry with diamond quantum sensors},
  volume = {378},
  doi = {10.1126/science.ade9858},
  pages = {1301--1305},
  number = {6626},
  journal = {Science},
  publisher = {American Association for the Advancement of Science},
  author = {Rovny, Jared and Yuan, Zhiyang and Fitzpatrick, Mattias and Abdalla, Ahmed I. and Futamura, Laura and Fox, Carter and Cambria, Matthew Carl and Kolkowitz, Shimon and de Leon, Nathalie P.},
  year = {2022}
}

@article{rovny_nanoscale_2024,
  title = {Nanoscale diamond quantum sensors for many-body physics},
  volume = {6},
  doi = {10.1038/s42254-024-00775-4},
  pages = {753--768},
  number = {12},
  journal = {Nature Reviews Physics},
  publisher = {Nature Publishing Group},
  author = {Rovny, Jared and Gopalakrishnan, Sarang and Jayich, Ania C. Bleszynski and Maletinsky, Patrick and Demler, Eugene and de Leon, Nathalie P.},
  year = {2024}
}

@article{salikhov_theory_1981,
  author = {Salikhov, K. M. and Dzuba, S. A. and Raitsimring, A. M.},
  title = {The theory of electron spin-echo signal decay resulting from dipole-dipole interactions between paramagnetic centers in solids},
  journal = {Journal of Magnetic Resonance},
  volume = {42},
  pages = {255},
  year = {1981},
  doi = {10.1016/0022-2364(81)90216-X}
}

@article{schatzle_spin_2024,
  author = {Sch\"{a}tzle, Philip and Ghassemizadeh, Reyhaneh and Urban, Daniel F. and Wellens, Thomas and Knittel, Peter and Reiter, Florentin and Jeske, Jan and Hahn, Walter},
  title = {Spin coherence in strongly coupled spin baths in quasi-two-dimensional layers},
  journal = {Physical Review B},
  volume = {110},
  pages = {L220302},
  year = {2024},
  doi = {10.1103/PhysRevB.110.L220302}
}

@article{scholten_multi-species_2024,
  title = {Multi-species optically addressable spin defects in a van der Waals material},
  volume = {15},
  doi = {10.1038/s41467-024-51129-8},
  pages = {6727},
  number = {1},
  journal = {Nature Communications},
  publisher = {Nature Publishing Group},
  author = {Scholten, Sam C. and Singh, Priya and Healey, Alexander J. and Robertson, Islay O. and Haim, Galya and Tan, Cheng and Broadway, David A. and Wang, Lan and Abe, Hiroshi and Ohshima, Takeshi and Kianinia, Mehran and Reineck, Philipp and Aharonovich, Igor and Tetienne, Jean-Philippe},
  year = {2024}
}

@book{schweiger_principles_2001,
  author = {Schweiger, Arthur and Jeschke, Gunnar},
  title = {Principles of Pulse Electron Paramagnetic Resonance},
  publisher = {Oxford University Press},
  address = {Oxford},
  year = {2001}
}

@article{seo_quantum_2016,
  title = {Quantum decoherence dynamics of divacancy spins in silicon carbide},
  volume = {7},
  doi = {10.1038/ncomms12935},
  number = {1},
  journal = {Nature Communications},
  author = {Seo, Hosung and Falk, Abram L. and Klimov, Paul V. and Miao, Kevin C. and Galli, Giulia and Awschalom, David D.},
  year = {2016},
  pages = {12935}
}

@article{shen_detection_2023,
  title = {Detection of Quantum Signals Free of Classical Noise via Quantum Correlation},
  volume = {130},
  doi = {10.1103/PhysRevLett.130.070802},
  pages = {070802},
  number = {7},
  journal = {Physical Review Letters},
  publisher = {American Physical Society},
  author = {Shen, Yang and Wang, Ping and Cheung, Chun Tung and Wrachtrup, J{\"o}rg and Liu, Ren-Bao and Yang, Sen},
  year = {2023}
}

@article{stern_quantum_2024,
  title = {A quantum coherent spin in hexagonal boron nitride at ambient conditions},
  volume = {23},
  doi = {10.1038/s41563-024-01887-z},
  pages = {1379--1385},
  number = {10},
  journal = {Nature Materials},
  publisher = {Nature Publishing Group},
  author = {Stern, Hannah L. and M. Gilardoni, Carmem and Gu, Qiushi and Eizagirre Barker, Simone and Powell, Oliver F. J. and Deng, Xiaoxi and Fraser, Stephanie A. and Follet, Louis and Li, Chi and Ramsay, Andrew J. and Tan, Hark Hoe and Aharonovich, Igor and Atat{\"u}re, Mete},
  year = {2024}
}

@article{tarkanyi_understanding_2026,
  title = {Understanding Decoherence of the Boron Vacancy Center in Hexagonal Boron Nitride},
  volume = {36},
  doi = {10.1002/adfm.202511300},
  pages = {e11300},
  number = {21},
  journal = {Advanced Functional Materials},
  author = {T{\'a}rk{\'a}nyi, Andr{\'a}s and Iv{\'a}dy, Viktor},
  year = {2026}
}

@article{taylor_high-sensitivity_2008,
  title = {High-sensitivity diamond magnetometer with nanoscale resolution},
  volume = {4},
  doi = {10.1038/nphys1075},
  pages = {810--816},
  number = {10},
  journal = {Nature Physics},
  author = {Taylor, J. M. and Cappellaro, P. and Childress, L. and Jiang, L. and Budker, D. and Hemmer, P. R. and Yacoby, A. and Walsworth, R. and Lukin, M. D.},
  year = {2008}
}

@article{tetienne_quantum_2017,
  title = {Quantum imaging of current flow in graphene},
  volume = {3},
  doi = {10.1126/sciadv.1602429},
  pages = {e1602429},
  year = {2017},
  number = {4},
  journal = {Science Advances},
  publisher = {American Association for the Advancement of Science},
  author = {Tetienne, Jean-Philippe and Dontschuk, Nikolai and Broadway, David A. and Stacey, Alastair and Simpson, David A. and Hollenberg, Lloyd C. L.}
}

@article{tibiassy_coherent_2026,
  author = {Tibi\'{a}ssy, Adalbert and Patrickson, Charlie J. and Poirier, Thomas and Edgar, James H. and Lopez-Rodriguez, Bruno and Iv\'{a}dy, Viktor and Luxmoore, Isaac J.},
  title = {Coherent Control of Nitrogen Nuclear Spins via the {$V_\text{B}^-$} Center in Hexagonal Boron Nitride},
  journal = {Advanced Functional Materials},
  volume = {36},
  number = {33},
  pages = {e24710},
  year = {2026},
  doi = {10.1002/adfm.202524710}
}

@article{tyryshkin_electron_2012,
  author = {Tyryshkin, Alexei M. and Tojo, Shinichi and Morton, John J. L. and Riemann, Helge and Abrosimov, Nikolai V. and Becker, Peter and Pohl, Hans-Joachim and Schenkel, Thomas and Thewalt, Michael L. W. and Itoh, Kohei M. and Lyon, S. A.},
  title = {Electron spin coherence exceeding seconds in high-purity silicon},
  journal = {Nature Materials},
  volume = {11},
  pages = {143},
  year = {2012},
  doi = {10.1038/nmat3182}
}

@article{weston_native_2018,
  title = {Native point defects and impurities in hexagonal boron nitride},
  volume = {97},
  doi = {10.1103/PhysRevB.97.214104},
  pages = {214104},
  number = {21},
  journal = {Physical Review B},
  author = {Weston, L. and Wickramaratne, D. and Mackoit, M. and Alkauskas, A. and Van de Walle, C. G.},
  year = {2018}
}

@article{whitefield_magnetic_2023,
  title = {Magnetic Field Sensitivity Optimization of Negatively Charged Boron Vacancy Defects in {hBN}.},
  volume = {n/a},
  doi = {10.1002/qute.202300118},
  pages = {2300118},
  journal = {Advanced Quantum Technologies},
  author = {Whitefield, Benjamin and Toth, Milos and Aharonovich, Igor and Tetienne, Jean-Philippe and Kianinia, Mehran},
  year = {2023}
}

@article{whitefield_narrowband_2026,
  title = {Narrowband quantum emitters in hexagonal boron nitride with optically addressable spins},
  doi = {10.1038/s41563-025-02458-6},
  pages = {1--8},
  journal = {Nature Materials},
  publisher = {Nature Publishing Group},
  author = {Whitefield, Benjamin and Zeng, Helen Zhi Jie and Liddle-Wesolowski, James and Robertson, Islay O. and Ganyecz, {\'A}d{\'a}m and Iv{\'a}dy, Viktor and Watanabe, Kenji and Taniguchi, Takashi and Toth, Milos and Tetienne, Jean-Philippe and Aharonovich, Igor and Kianinia, Mehran},
  year = {2026}
}

@article{yang_quantum_2008,
  title = {Quantum many-body theory of qubit decoherence in a finite-size spin bath},
  volume = {78},
  doi = {10.1103/PhysRevB.78.085315},
  number = {8},
  journal = {Physical Review B},
  author = {Yang, Wen and Liu, Ren-Bao},
  year = {2008},
  pages = {085315}
}

@article{zhao_sub-nanotesla_2023,
  title = {Sub-nanotesla sensitivity at the nanoscale with a single spin},
  volume = {10},
  doi = {10.1093/nsr/nwad100},
  pages = {nwad100},
  number = {12},
  journal = {National Science Review},
  author = {Zhao, Zhiyuan and Ye, Xiangyu and Xu, Shaoyi and Yu, Pei and Yang, Zhiping and Kong, Xi and Wang, Ya and Xie, Tianyu and Shi, Fazhan and Du, Jiangfeng},
  year = {2023}
}

@article{zhong_ultrasensitive_2025,
  title = {Ultrasensitive Pressure Sensing with Boron Vacancy Defects in Hexagonal Boron Nitride: In-Situ Pressure Imaging of Two-Dimensional Heterostructures under High Pressure},
  volume = {12},
  doi = {10.1021/acsphotonics.5c00670},
  pages = {3717--3724},
  number = {7},
  journal = {{ACS} Photonics},
  publisher = {American Chemical Society},
  author = {Zhong, Cheng and Mai, Di and Wang, Yupeng and Wang, He and Dai, Rucheng and Wang, Zhongping and Sun, Xiaoyu and Zhang, Zengming},
  year = {2025}
}

@article{zhou_sensing_2024,
  title = {Sensing spin wave excitations by spin defects in few-layer-thick hexagonal boron nitride},
  volume = {10},
  doi = {10.1126/sciadv.adk8495},
  pages = {eadk8495},
  number = {18},
  journal = {Science Advances},
  publisher = {American Association for the Advancement of Science},
  author = {Zhou, Jingcheng and Lu, Hanyi and Chen, Di and Huang, Mengqi and Yan, Gerald Q. and Al-matouq, Faris and Chang, Jiu and Djugba, Dziga and Jiang, Zhigang and Wang, Hailong and Du, Chunhui Rita},
  year = {2024}
}

\end{document}